\documentclass[11pt]{article}
\pdfoutput=1 
\usepackage{jheppub} 
\usepackage[T1]{fontenc}

\usepackage{amsfonts}
\usepackage{CJKutf8}
\usepackage{verbatim}
\usepackage{mathtools}
\usepackage{color}
\usepackage{xcolor}
\usepackage[all]{xy}
\usepackage{simplewick}
\usepackage{setspace}
\usepackage{array}
\usepackage{amsthm}
\usepackage{cleveref}
\usepackage{enumitem}
\usepackage{bbm}
\usepackage{bbold}
\usepackage{physics}
\usepackage[utf8]{inputenc}
\usepackage{lmodern}
\usepackage{microtype}
\usepackage[skip=8pt]{subcaption}
\newcommand{\ii}{\mathrm{i}}

\newcommand{\e}{e}
\newcommand{\sgn}{\operatorname{sgn}}

\newcommand{\eref}[1]{(\ref{#1})}
\newcommand{\nn}{\nonumber}

\newcommand{\be}{\begin{eqnarray}}
\newcommand{\ee}{\end{eqnarray}}

\newcommand{\bmat}{\left ( \begin{array}{cc} }
\newcommand{\emat}{\end{array} \right ) }
\newcommand{\del}{\partial}

\def\Tr{\textrm{Tr}}

\newcommand{\beq}{\begin{equation}}
\newcommand{\beqs}{\begin{equation*}}
\newcommand{\eeq}{\end{equation}}
\newcommand{\eeqs}{\end{equation*}}

\allowdisplaybreaks

\title{Chaos and Quasi-Normal Modes of the Lindblad SYK Model}
\author[a]{Xianlong Liu,}
\author[b]{Jacobus J. M. Verbaarschot,}
\author[a]{and Jie-ping Zheng}

\affiliation[a]{
    Shanghai Center for Complex Physics,
	School of Physics and Astronomy, \\ 
    Shanghai Jiao Tong University, Shanghai 200240, China
}
 
\affiliation[b]{
    Department of Physics and Astronomy,
    Stony Brook University, \\
    Stony Brook, New York 11794, USA
}
\emailAdd{xianlong\_liu@sjtu.edu.cn}
\emailAdd{jacobus.verbaarschot@stonybrook.edu}
\emailAdd{jpzheng@sjtu.edu.cn}

\abstract{ 
  In this paper we obtain the quasi-normal modes (QNMs) of the four-body Sachdev--Ye--Kitaev (SYK) model coupled to a Markovian bath using linear jump operators of strength $\mu$. Following techniques developed by Dodelson, we obtain the exact Taylor expansion of the retarded Green's function by solving the Schwinger--Dyson (SD) equations of the Lindblad evolution on a Keldysh contour. Performing an analytic continuation using Pad\'e approximants, we obtain approximately the 20 lowest QNMs and their amplitudes. For increasing dissipation strength $\mu$, we find exceptional points when a pair of complex conjugate resonances coalesces into a pair of real resonances so that they become purely decaying modes, or vice versa. All the exceptional points for the seven lowest resonances occur below the dissipation strength at which the Lyapunov exponent vanishes. This is consistent with a chaotic--integrable transition from a four-body to a two-body SYK model for the corresponding vectorized Lindblad operator. A full perturbative solution of the kernel equation is obtained as well. An accurate description of the Green's function only requires the five lowest modes, and reproduces the full $\mu$-dependence of the Lyapunov exponent.
  A systematic perturbative solution of the SD equations is also obtained in the large-$\mu$ limit.
}

\begin{document}

\maketitle

\section{Introduction}

Realistic quantum systems are inevitably coupled to the environment which can be an essential part of their dynamics. This may lead to decoherence of the wave function and dissipation. 
Examples can be found in all areas of physics, including heavy quarkonia in the quark--gluon plasma \cite{akamatsu2022quarkonium}, qubits in quantum computers \cite{preskill1999battling}, entanglement with the internal degrees of freedom of a black hole \cite{biggs2024comparing}, the formation of a compound nucleus \cite{Verbaarschot:1985jn} and atom traps~\cite{wolswijk2025trapping}. 

In this paper, we will study Markovian dissipation for the Sachdev--Ye--Kitaev (SYK) model, where the evolution of the density matrix is given by the Lindblad equation. The SYK model has its origin in nuclear physics~\cite{french1970,bohigas1971,Gervois:1972owy,mon1975},
but through the work of Kitaev \cite{kitaevsimple}, it was realized that the model is maximally chaotic \cite{maldacena2015,Maldacena:2016hyu} 
in the low-temperature limit, a property it shares with the dynamics of shockwaves on the horizon of a black hole. This observation spurred a large amount of activity related to the SYK model. The dissipative SYK model was introduced  independently in two papers \cite{Sa:2021tdr,Kulkarni:2021gtt}, which were followed by a large number of studies. Some of the early works focused on the classification of such systems according to anti-unitary symmetries \cite{Garcia-Garcia:2021rle,Sa:2022kvq,Kawabata:2022cpr,Garcia-Garcia:2023yet}, operator growth and Krylov complexity \cite{Bhattacharjee:2022lzy,Bhattacharjee:2023uwx,bhattacharya2022,Liu:2024stj,Garcia-Garcia:2024tbd}, and quasi-normal modes and exceptional points \cite{Kawabata:2022osw,Zheng:2025apa}.

Because the low-energy limit of the SYK model is dual to Jackiw--Teitelboim (JT) gravity~\cite{Jackiw:1984je,Teitelboim:1983ux}, the properties of quasi-normal modes in the SYK model are of interest for the behavior of quasi-normal modes in JT gravity \cite{maldacena2015,Bagrets:2016cdf,Altland:2024ubs}. In gravity, quasi-normal modes govern the ringdown of perturbed black holes~\cite{Vishveshwara:1970zz,Berti:2009kk}, and in AdS/CFT their complex frequencies appear as poles of the retarded Green's function in the dual thermal field theory~\cite{Horowitz:1999jd,Birmingham:2001pj,Son:2002sd,Kovtun:2005ev}. This was the motivation of Dodelson \cite{Dodelson:2024atp} who obtained the quasi-normal modes of the
SYK model both at infinite and at finite temperature \cite{Dodelson:2024atp,Dodelson:2026gak,Buric:2026qsp}. In the large-$q$ limit it is possible to
derive analytical results for the modes \cite{maldacena2015,Dodelson:2024atp}, but at finite $q>2$ only numerical results could be obtained. Dodelson used the analytic continuation of the retarded Green's function $G^{\rm{R}}(t)$ in the time domain to obtain the decay modes for late times. This worked because the Taylor expansion of the Green's function in powers of $t$ has a finite convergence radius. An analytic continuation was obtained by fitting a resonance expansion of $G^{\rm{R}}(t)$ using its Taylor expansion, which was calculated exactly from the Schwinger--Dyson (SD) equations. This required a very high numerical precision. For example, to obtain approximately 20 resonances, linear algebra at intermediate steps of the calculation needed to be performed with 1000 or so digits. In parallel, related Pad\'{e} resummations have been employed in Refs.~\cite{Dodelson:2026gak,Garcia-Garcia:2026fpf}. In this work, we also construct a Pad\'{e} approximant of the retarded Green's function directly in frequency space, from which both the quasi-normal frequencies and their residues can be extracted.

One question we address in this paper is the effect of dissipation on the chaotic dynamics of the SYK model. In earlier work it
was shown that operator growth saturates
\cite{Bhattacharjee:2022lzy,Bhattacharjee:2023uwx} or that  the Lyapunov exponent crosses zero at a critical dissipation strength \cite{Liu:2024stj,Garcia-Garcia:2024tbd}. Later it was found that this is a feature of the two-body nature of the dissipative term in the Lindblad equation
\cite{Liu:2026mva,Pelliconi:2026hoy} and may not be present in non-Markovian systems \cite{Zheng:2026jxp}. In this paper we will ask to what extent the vanishing of the Lyapunov exponent is related to the behavior of the resonances.

We have obtained  several new results. We show that the quasi-normal mode expansion, obtained from perturbation theory in powers of the time $J t$, gives an accurate description of the Green's function. We find that the generally complex modes have exceptional points (EPs) where two complex modes collide to form a real pair, or where two real modes collide to form a complex pair. Exceptional points are only found in the region where the Lyapunov exponent is positive, at least for the seven lowest-lying modes. We have also succeeded in obtaining the Lyapunov exponent from a perturbative (in time) calculation with results that are in complete agreement with direct solutions of the Schwinger--Dyson equations and Bethe--Salpeter equations \cite{Garcia-Garcia:2024tbd,Liu:2024stj}.

Exceptional points have been studied in the literature (see for example \cite{heiss2012physics,bergholtz2021exceptional} and references therein) including exceptional points of Liouvillians \cite{minganti2019quantum}.
Exceptional points are degeneracies of non-Hermitian operators at which the eigenvalues and right eigenvectors coalesce \cite{heiss2012physics,bergholtz2021exceptional}.
For the Lindblad SYK with quantum jump operators that are linear or randomly quadratic in the Majorana fermions, the disappearance of oscillations in the late-time Green's function and the associated square-root behavior of the oscillation frequency observed in Refs.~\cite{Sa:2021tdr,Kulkarni:2021gtt,Garcia-Garcia:2022adg} suggest an EP at some dissipation strength. More recently, Ref.~\cite{Zheng:2025apa} provided evidence that the nonmonotonic dependence of the relaxation rate on the dissipation strength $\mu$ is closely related to EPs in the low-lying Liouvillian spectrum. In this work, we directly resolve the coalescing resonances and their residues in the large $N$ limit and uncover a rich structure of the exceptional points involving higher-lying quasi-normal modes.

This work is organized as follows. In \cref{sec:model}, we introduce the dissipative SYK model. The perturbative expansion is discussed in \cref{sec:pert_exp}, and the analytic continuation is worked out in \cref{sec:analytic_by_Pade}, allowing us to obtain the $\mu$-dependence of the 20 lowest resonances and their amplitudes, presented in \cref{sec:resonance_results}. This section also provides a detailed study of the exceptional points, including the behavior of the amplitudes. The large-$\mu$ limit is analyzed in \cref{sec:large_mu}. 
The perturbative calculation of the out-of-time-ordered correlator (OTOC) is worked out in \cref{sec:Out-of-time-ordered_correlators}, and concluding remarks are made in \cref{sec:conclusions}.
Additional technical results are given in several appendices.

\section{Model}
\label{sec:model}

We study the even-$q$ SYK model with Hamiltonian 
\begin{equation}
    H = \ii^{\frac{q}{2}} \sum_{1 \leq j_1 < \dots < j_{q} \leq N} J_{j_1 \dots j_q} \psi_{j_1} \dots \psi_{j_{q}} \, .
\end{equation}
Here the Majorana fermions $\psi_i$ ($i=1, 2, \dots, N$) obey the anti-commutation relations $\{\psi_i, \psi_j\} = \delta_{i j}$. The random couplings $J_{j_1 \dots j_q}$ are drawn from a Gaussian distribution with 
\begin{equation}
    \langle J_{j_1 \dots j_q} \rangle = 0 \, , \quad
    \langle (J_{j_1 \dots j_q})^{2} \rangle = \frac{(q-1)! J^2}{N^{q-1}} \, .
\end{equation}
We consider the coupling of the SYK model to a Markovian bath with dynamics given by the Lindblad equation,
\begin{equation}
    \dv{\rho}{t} = \mathcal{L}(\rho) = - \ii [H, \rho] + \sum_{j=1}^{N} \biggl(
        L_j \rho L_j^{\dagger}
        - \frac{1}{2} \{L_j^\dagger L_j, \rho \}
    \biggr) \, ,
\end{equation}
where $\rho(t)$ is the density matrix, and the
jump operators are defined as \cite{Garcia-Garcia:2022adg} 
\begin{equation}
    L_j = \sqrt{\mu} \, \psi_j \, , \quad j = 1, \dots, N \, .
\end{equation}
We will evaluate the time evolution of the density matrix on a Keldysh contour $\mathcal{C} = \mathcal{C}^+ \cup \mathcal{C}^-$ with real time from $-\infty$ to $\infty$ (branch $\mathcal{C}^+$)  and then back from $+\infty $ to $-\infty$ (branch $\mathcal{C}^-$). The time variable will be denoted by $t^+$ and $t^-$, respectively. To simplify notation, we introduce $z \equiv (t, a) \in \mathcal{C}$ to denote the contour time, which combines the branch index $a = \pm$ and the time $t$. The contour integration for some function $f(z)$ then reads
\begin{equation}
    \int_{\mathcal{C}} f(z) \dd{z} = \sum_{a = \pm} \int_{-\infty}^{\infty} \sgn(a) f_a(t) \dd{t} .
\end{equation}
The action for the path integral on the Keldysh contour is given by
\begin{equation}
    \ii S = \ii \int_{\mathcal{C}}
    \Biggl[
        \frac{1}{2} \sum_{j} \psi_j(z) \ii \partial_z \psi_j(z) - H[\psi_j(z)]
    \Biggr] \! \dd{z} 
    + \mu \iint_{\mathcal{C}} K(z_1, z_2) \sum_{j} \psi_j(z_1) \psi_j(z_2) \dd{z_1}\! \dd{z_2} ,
\end{equation}
with
\be
K(t_1^+, t_2^-) =\delta (t_1-t_2) \quad \text{and} \quad
K(t_1^+, t_2^+) = K(t_1^-, t_2^-) =K(t_1^-, t_2^+) =0 \, .
\ee
After averaging over the randomness and introducing the collective variables
\begin{equation}
    G(z_1, z_2) \equiv - \frac{\ii}{N} \sum_{j=1}^{N} \psi_{j}(z_1) \psi_j(z_2) \, ,
\end{equation}
the action becomes
\be
\ii S &=&\frac N2 \left[
    \Tr_{\mathcal{C}} \log (\ii\del_z -\Sigma)
    -\iint_{\mathcal{C}}\Sigma(z,z') G(z,z') \dd{z} \dd{z'}
    -\frac{\ii^q J^2}q \iint_{\mathcal{C}} G(z, z')^{q} \dd{z} \dd{z'}\right. \nn\\
    && \qquad \left.  
        + 2\ii \mu \iint_{\mathcal{C}} K(z,z') G(z,z') \dd{z}\dd{z'}  
    \right] .
\label{ssigg}
\ee
Writing out the integration variables in terms of $t^+ \in \mathcal{C}^+$ and  $t^- \in \mathcal{C}^-$ and using the notation
\be
G_{ab}(t_1, t_2) = -\frac{\ii}{N} \sum_{j=1}^N \psi_j(t_1^a) \psi_j(t_2^b) 
\ee
and similarly for $\Sigma_{ab}(t_1,t_2)$, the antisymmetry of the Majorana fermions imposes the relation $G_{ab}(t_1, t_2) = - G_{ba}(t_2, t_1)$. 
The Schwinger--Dyson (SD) equations of the action \eref{ssigg} are given by
\begin{align}
    & \sum_{c=\pm} \int_{-\infty}^{\infty} \sgn(c) 
    \bigl[(\ii \partial_{t_1} - \Sigma)_{ac}(t_1, t_3)\bigr] 
    G_{cb}(t_3, t_2) \dd{t_3} = \sgn(a) \delta_{ab} \delta(t_1 - t_2) \, , \\
    & \Sigma_{ab}(t_1, t_2) = - \ii^{q} J^2 \bigl[G_{ab}(t_1, t_2)\bigr]^{q-1} + \ii \mu \bigl[
        K_{ab}(t_1, t_2)
        - K_{ba}(t_2, t_1)
    \bigr]
    \, .
\end{align}
SD equations of this model were worked out in \cite{Garcia-Garcia:2022adg}, and below we will use $G_{ab}$
and $\Sigma_{ab}$ to denote the solutions of the SD equations. We will be interested in the steady state with time-translation symmetry so that $G_{ab}(t_1, t_2) = G_{ab}(t_1 - t_2)$ and likewise for the self-energy $\Sigma$. The Green's functions $G_{++}$ and $G_{--}$ can be expressed in  terms of $G_{+-}$ and $G_{-+}$ with the exact sum rule $G_{++} + G_{--} = G_{+-} + G_{-+}$. In addition, the Green's functions satisfy
the Hermiticity relations $[G_{++}(t_1, t_2)]^{\dagger} = G_{--}(t_1, t_2)$ and  $[G_{+-}(t_1, t_2)]^{\dagger} = G_{-+}(t_1, t_2)$. 
It is generically convenient to take either the ``greater'' or ``lesser'' Green's functions, defined as $G^> \equiv G_{-+}$ and $G^< \equiv G_{+-}$, respectively.
Due to the Hermiticity of the jump operators, the density matrix in the steady state is the identity and therefore is at infinite temperature. Consequently, the Kubo--Martin--Schwinger symmetry implies that $G^>(t) = - G^<(t)$.
Together with the Hermiticity relation $[G^>(t)]^\dagger = G^<(t)$, it implies that $G^{>}(t)$ and $G^<(t)$ are purely imaginary, leaving only one independent component.

The SD equations are significantly simplified using the retarded Green's function.
Defining
\be
G^{\rm{R}}(t)&=&G_{++}(t) - G_{+-}(t) = \theta(t) [G^>(t) - G^<(t)] = 2 \theta(t) G^>(t) \, ,
\label{grlg}
\\ \qquad 
\Sigma^{\rm{R}}(t) &=& \Sigma_{++}(t)- \Sigma_{+-}(t)  = \theta(t) [\Sigma^>(t) - \Sigma^<(t)] \, ,
\ee
we can write the Schwinger--Dyson equations as
\begin{align}
&  \ii \partial_t G^{\mathrm{R}}(t) - \int_0^{t} \Sigma^{\mathrm{R}}(t - t') G^{\mathrm{R}}(t') \dd{t'} = \delta(t) \, , \label{sd1}\\
& \Sigma^{\mathrm{R}}(t) = - \ii^{q} 2 J^2 \theta(t) \bigl[G^>(t)\bigr]^{q-1} - \ii \mu \delta(t) \, ,
\end{align}
where $\theta(t)$ is the Heaviside step function. 
Using the Fourier transform
\be
    f(t) = \int_{-\infty}^{\infty} f(\omega) \e^{-\ii \omega t} 
    \frac{\dd{\omega}}{2 \pi} \, , 
    \quad
    f(\omega) = \int_{-\infty}^{\infty} f(t) \e^{\ii \omega t} \dd{t} ,
\ee
in frequency space  equation \eref{sd1} simplifies to
\begin{equation}
    \bigl[\omega - \Sigma^{\mathrm{R}}(\omega)\bigr] G^{\mathrm{R}}(\omega) = 1 \, .
\end{equation}
The SD equations can be further simplified by introducing the real function
$\widetilde{G} (t)$,
\begin{equation}
    G^{\mathrm{R}}(t) = - \ii \theta(t) e^{-\mu t} \widetilde{G}(t) \, , 
\end{equation}
with initial conditions $\widetilde{G}(0)=1$ and $\widetilde{G}'(0^+) = 0$.
Defining $\mathcal{J}^2 \equiv J^2 / 2^{q-2}$, for $t > 0$ the SD equation reduces to
\begin{equation} 
    \label{eq:reduced_SD}
    \widetilde{G}'(t) + \mathcal{J}^2 \int_0^t \widetilde{\Sigma}(t - t') \widetilde{G}(t') \dd{t'} = 0 ,
    \quad
    (t > 0) \, ,
\end{equation}
where
\be
\widetilde{\Sigma}(t)=e^{-\mu(q-2)t} \widetilde{G}(t)^{q-1} \, .
\label{eq:wide_G_Sigma_def}
\ee

In the next section, we seek a resonance expansion of the Green's function by solving the SD equations perturbatively in powers of $t$.

\section{Perturbative expansion}
\label{sec:pert_exp}

\begin{figure}[!t]
\begin{center}
    \includegraphics[width=0.45\textwidth]{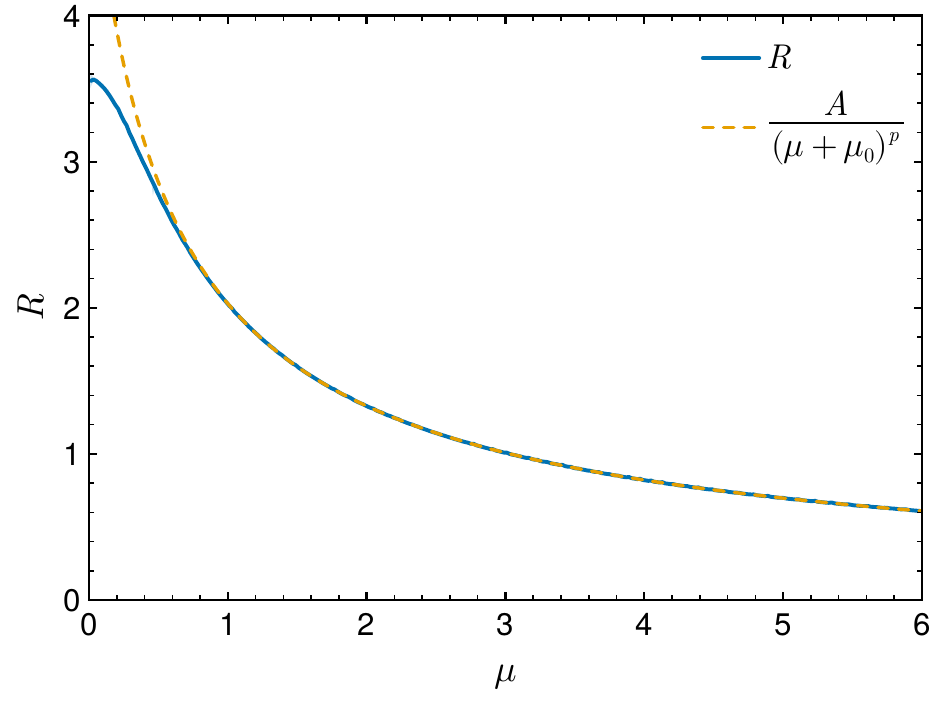}
    \caption{Radius of convergence $R$ versus $\mu$ for $q=4$ and $J=1$. The dashed curve is an empirical fit of the form $A / (\mu + \mu_0)^{p}$ over the range $1 \leq \mu \leq 6$, giving $A \approx 2.717$, $\mu_0 \approx 0.439$ and $p \approx 0.803$.}
    \label{rcon}
\end{center}
\end{figure}

In this section, we evaluate the perturbative expansion of the Green's function as a function of the dissipation strength $\mu$. 
We consider the Taylor expansion of the reduced Green's function in time about $t=0^+$,
\begin{equation}
    \label{eq:h_widetildeG_short_time_expansion}
 \widetilde{G}(t) = \sum_{n=0}^{\infty} \frac{c_n}{n!} t^n 
\end{equation}
with initial conditions $ c_0 =  1$ and  $c_1 = 0$. 
The radius of convergence of this series can be estimated using
the Cauchy--Hadamard theorem\footnote{
    For $\mu>0$ successive coefficients oscillate, and it is not possible to obtain the radius of convergence $R$ from the ratio of successive coefficients. We estimate $R$ from the lower envelope of $\abs{c_n/n!}^{-1/n}$ at large $n$.}
\begin{equation}
    \label{eq:Cauchy_Hadamard_theorem}
    R^{-1}
     = \limsup_{n\rightarrow \infty} \biggl(\frac{\abs{c_n}}{n!}\biggr)^{1/n} \, .
\end{equation}
Its $\mu$-dependence shown in \cref{rcon} demonstrates that the  radius of convergence shrinks with increasing dissipation.

For $\mu=0$ the convergence radius can be related to the Lyapunov exponent as follows.
In closed quantum systems, the linear Lanczos growth law with slope $\alpha$ gives the singularity nearest to the origin on the complex plane at $t = \pm \ii \pi / (2\alpha)$ \cite{Parker:2018yvk,Avdoshkin:2019trj,Gu:2021xaj}. This results in a bound on the Lyapunov exponent $\lambda_{\mathrm{L}} \leq 2 \alpha$ which turns out to be sharp. This  implies $R \leq \pi / \lambda_{\mathrm{L}} \simeq 3.58$ for $q=4$, which  is close to the
numerical result of 3.56 in \cref{rcon}. However, for dissipative dynamics, $\mu > 0$, the bound on the Lyapunov exponent is no longer sharp. Whether an analogous bound holds for the dissipative dynamics remains open.

Note that multiplying by a factor of $\e^{-\mu t}$ does not modify the radius of convergence, so that $G^{\mathrm{R}}(t)$ ($t>0$) and the reduced $\widetilde{G}(t)$ have the same radius of convergence $R$.
The advantage of using the Taylor expansion of $\widetilde{G}(t)$ is that the Fourier transform of $\exp(-\mu t)\widetilde G(t)$ converges for each of its terms.

To reach later times, we analytically continue the Green's function using Pad\'e continuation in frequency space, which will be discussed after we have derived the recursion relation for the coefficients $c_n$ in the next subsection.

%

\subsection{Recursion relations}

In this subsection we derive recursion relations for the  coefficients $c_n$ for $n \geq 2$. To proceed, we consider the Taylor  expansion of the reduced self-energy $\widetilde{\Sigma}(t)$, equation~\eqref{eq:wide_G_Sigma_def},
\begin{equation}
    \widetilde{\Sigma}(t) = \sum_{n=0}^{\infty} \frac{d_n}{n!} t^n \, .
\end{equation}
The reduced SD equation \eqref{eq:reduced_SD} relates $\{d_n\}$ and $\{c_n\}$. For this purpose, let $b_n$ denote the $n$-th time derivative of $\widetilde{G}^{q-1}$ at $t=0$, 
\begin{equation}
    b_n = \left. \frac{\dd^n}{\dd{t}^n} \Bigl[\widetilde{G}(t)\Bigr]^{q-1} \right|_{t=0^+} 
    = \sum_{\substack{n_1 + n_2 + \dots + n_{q-1} = n \\ n_k \geq 0}} \frac{n!}{n_1! n_2! \dots n_{q-1}!} c_{n_1} c_{n_2} \dots c_{n_{q-1}} \, .
\end{equation}
Then
\begin{equation}
    d_n= \sum_{\ell=0}^n \binom{n}{\ell} b_{\ell} \bigl(-\mu(q-2) \bigr)^{n-\ell} \, .
\end{equation}
Substitution into the reduced SD equation \eqref{eq:reduced_SD} and using
\be
  \frac{1}{k! \, \ell!} \int_0^t (t-t')^k{t'}^\ell \dd{t'} = \frac{1}{(k+\ell+1)!} t^{k+\ell+1} 
\ee
yields the recursion relation
\be
c_{n+1} = - \mathcal{J}^2 \sum_{k=0}^{n-1} c_{n-k-1}  d_k \, , 
\quad 
(n \geq 1) \, ,
\label{eq:recur}
\ee
together with the initial conditions 
\begin{equation}
    c_0 = 1 \, , \quad
    c_1 = 0 \, , \quad
    \text{and} \quad
    d_0 = 1 \, .
\end{equation}
Note that the recursion \eref{eq:recur} maps $ \{ c_0,c_1,\dots, c_{n-1} \} $ to $ c_{n+1}$. 
The first few coefficients are given by
\begin{align}
c_2  & = - \mathcal{J}^2 \, ,
& c_3  & = (q-2) \mu \mathcal{J}^2 \, , \nonumber \\
c_4  & = q \mathcal{J}^4 - [(q-2) \mu]^2 \mathcal{J}^2 \, ,
& c_5 & = -2 \mathcal{J}^4 \mu (q-2)(2q-1) + \mathcal{J}^2 [(q-2)\mu]^3 \, ,
\end{align}
and the term of highest degree in $\mu$ of $c_{n}$ is equal to $(-1)^{n-1} \mathcal{J}^2[(q-2)\mu]^{n-2}$, for $n \geq 2$ and $q > 2$. Note that at $\mu = 0$ the odd coefficients vanish.
For fixed $q$ these coefficients are polynomials in $\mu$ and $\mathcal{J}$ with integer coefficients. This permits an exact arithmetic calculation which can be automated in computer programs.
On a laptop, it takes only a few minutes to calculate the coefficients to order $t^{2000}$.

\section{Analytic continuation by Pad\'e approximants}
\label{sec:analytic_by_Pade}

While for the integrable SYK ($q=2$), the retarded Green's function has branch cuts \cite{Garcia-Garcia:2022adg}, for a chaotic system it is expected to decay exponentially in time with exponents that are known as the Ruelle--Pollicott resonances \cite{ruelle1986resonances,pollicott1985rate,Polchinsky,argentinians,Mori:2023qbd,Garcia-Garcia:2026nlo}.
The resonance or quasi-normal mode (QNM) expansion of the Green's function is then given by
\be
G^{\mathrm{R}}(t) = - \ii \theta(t) \sum_{k = 1}^{M} r_k e^{-\ii \omega_k t} \, , \quad \Im(\omega_k) < 0 \, .
\ee
An analytic continuation to all times is obtained by matching this expansion to the Taylor
expansion inside the radius of convergence.  
Its Fourier transform is equal to
\be
\label{eq:GR_omega_QNM_expansion}
G^{\mathrm{R}}(\omega) = \sum_{k = 1}^{M} \frac{r_k}{\omega -\omega_k} \, .
\ee
To connect with $\widetilde{G}(\omega)$, we express this as
\be
(\omega + \ii \mu) G^{\mathrm{R}}(\omega) 
= \frac{\displaystyle \sum_{k=1}^{M} r_k \prod_{\substack{j=1 , j\neq k}}^{M} (1- (\omega_j +\ii\mu)/(\omega+ \ii\mu))}{\displaystyle \prod_{k=1}^{M} (1- (\omega_k+\ii\mu)/(  \omega+\ii\mu))} \, .
\label{grpd}
\ee
As we will see next, equating the Pad\'e approximant of the truncated series of $\widetilde{G}(\omega)$ to \eref{grpd} will give us the resonance frequencies $\omega_k$.  

For a complex frequency $\omega$ with $\Im \omega > 0$, the Fourier transform of the Green's function is given by
\begin{equation}
  G^{\mathrm{R}}(\omega) 
    = - \ii \int_0^{\infty} \e^{\ii(\omega + \ii \mu) t} \widetilde{G}(t) \dd{t} = G^{\mathrm{R}}(\omega+ \ii\mu) \, .
\end{equation}
Removing the bare decay factor $\e^{-\mu t}$ is therefore equivalent to shifting the frequency by $\ii \mu$. Using the Taylor expansion equation~\eqref{eq:h_widetildeG_short_time_expansion} we obtain
\begin{equation}
    \label{eq:GR_frequency_space_expansion}
    G^{\mathrm{R}}(\omega) 
    = \sum_{n=0}^{\infty} \frac{\ii^{n} c_n}{(\omega + \ii \mu)^{n+1}} \, .
\end{equation}
In frequency space, \cref{eq:GR_frequency_space_expansion} gives the formal asymptotic expansion at infinity in the upper half plane.

The $[(M-1)/M]$ Pad\'e approximant of the perturbative expansion of the truncated Green's function given by
\be
 (\omega+\ii\mu) G^{\rm R}(\omega) =  \sum_{k=0}^{2M-1} \frac {\ii^k c_k}{(\omega+\ii\mu)^{k}}  =  \frac{ P_{M-1}(1/(\omega+\ii\mu))}{Q_{M}(1/(\omega+\ii\mu))}
 \label{eq:GR_Pade_z_def}
\ee
is unique using the normalization $Q_{M}(0) =1$. Since $ c_0 =1$ and $c_1=0$, we must also have $P_{M-1}(0) = 1$ and  $P_{M-1}'(0) = Q_{M}'(0)$. Therefore, the coefficients $c_2, \dots, c_{2M-1}$ determine the unknown parameters of the Pad\'e approximant \cite{Baker_Graves-Morris_1996}.

The Pad\'e approximant \eqref{eq:GR_Pade_z_def} is meromorphic on the whole complex frequency plane and has the same structure as the QNM expansion \eqref{eq:GR_omega_QNM_expansion}. The candidate quasi-normal frequencies and their residues (amplitudes) at an order $[(M-1)/M]$ approximant are obtained by equating the two. We find that
\be
Q_{M}(1/(\omega+\ii\mu)) = \prod_{k=1}^{M}(1- (\omega_k+\ii\mu)/(\omega+\ii\mu)) \, ,
\ee
so that the resonances, $\omega_k$, follow from the zeros of the $M$-th order polynomial $Q_{M}(1/(\omega+\ii\mu)) =0$.
Then, the coefficients $r_k$ can be obtained from the limit
\be
r_k=\lim_{\omega \to \omega_k} (\omega - \omega_k) G^{\mathrm{R}}(\omega) \, 
=\lim_{\omega \to \omega_k} (\omega - \omega_k)  \frac{ P_{M-1}(1/(\omega+\ii\mu))}
{(\omega+\ii\mu)Q_{M}(1/(\omega+\ii\mu))}\, .
\ee
Note that quasi-normal frequencies $\omega_k$ are determined by the pole equation, and the residues $r_k$ are given by the residue theorem. To verify the accuracy of these candidate QNMs, we check their convergence against the approximation order $M$. In particular, this may exclude a cut which, for 
a rational approximation, may also be represented by a sequence of poles.

The QNMs $(\omega_k, r_k)$ satisfy several consistency properties, which we discuss in order. First, to be consistent with the Taylor expansion \eqref{eq:h_widetildeG_short_time_expansion}, they must obey
\begin{equation}
    \sum_{k} r_k = 1 \, , \qquad
    \sum_{k} r_k \omega_k = - \ii \mu \, .
\end{equation}
Second, since $G^{\mathrm{R}}(-\omega^*) = -[G^{\mathrm{R}}(\omega)]^*$, a pole located on the imaginary axis must have a real residue, while every pole off the imaginary axis has a partner reflected across the imaginary axis
\begin{equation}
    (\omega_k, r_k) \quad \longleftrightarrow \quad (-\omega_k^*, r_k^*) \, .
\end{equation}
Therefore, there will be exceptional points as a function of $\mu$ when two complex quasi-normal modes turn into a pair of real quasi-normal modes, and vice versa.
Moreover, the zeros of the numerator $P_{M-1}(1/(\omega+\ii\mu))=0$ give the zeros of the truncated retarded Green's function in frequency space
\begin{equation}
    P_{M-1}(1/(\omega+\ii\mu)) = 0 
    \quad \Longleftrightarrow \quad
    G_{[(M-1)/M]}^{\mathrm{R}}(\omega) = 0 \, .
\end{equation}

For an order $t^{2000}$ perturbative result, we find agreement for about 20 resonances, which gives an indication of the accuracy of the method.

\subsection{Check of accuracy for the Pad\'e approximant}

In this subsection we compare two different numerical continuation methods of the Taylor expansion in the case of $q=4$, $J=1$, and $\mu = 1/4$. The first uses the aforementioned Pad\'e approximant method, while the second uses  Dodelson's method \cite{Dodelson:2024atp} which we summarize in appendix~\ref{app:dod}. Briefly speaking, the Dodelson method uses the perturbative data to construct a list of function values inside the radius of convergence, while the Pad\'e method directly uses the Taylor coefficients at time zero and constructs a rational approximation in frequency space.

\begin{figure}[t!]
\begin{center}
    \includegraphics[width=0.6\linewidth]{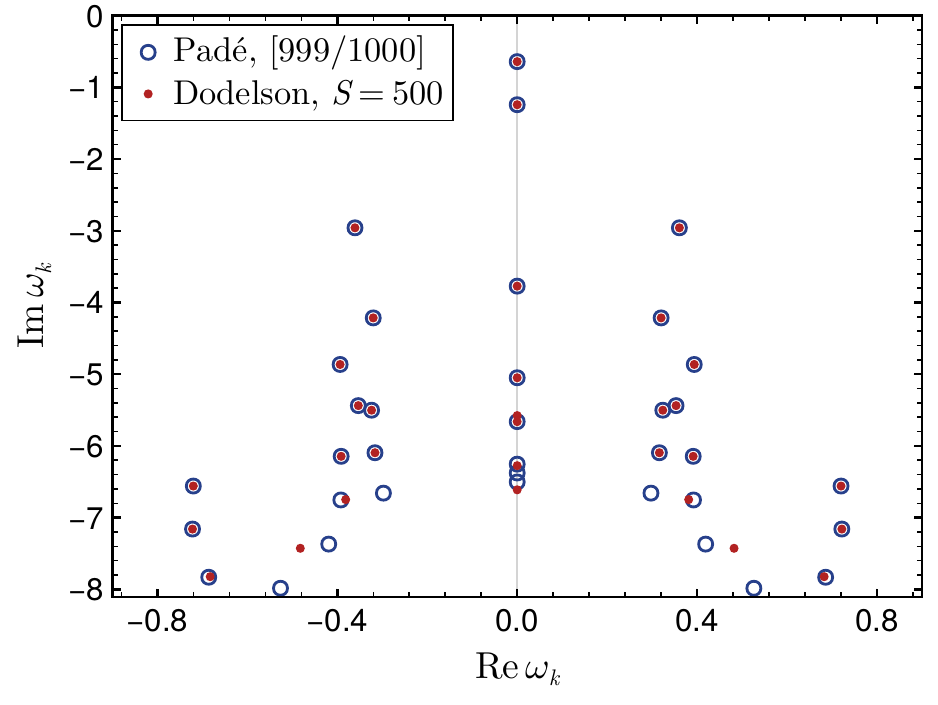}
    \caption{Comparison of pole locations between the Dodelson method (red disks) with $S=500$ and the Pad\'e method (blue circles) at order $[999/1000]$ using order $t^{2000}$ perturbation theory for the $q=4$ SYK model at $\mu=1/4$.
    }
    \label{fig:dod-pad}
\end{center}
\end{figure}

\begin{figure}[!t]
\begin{center}
    \includegraphics[width=0.45\textwidth]{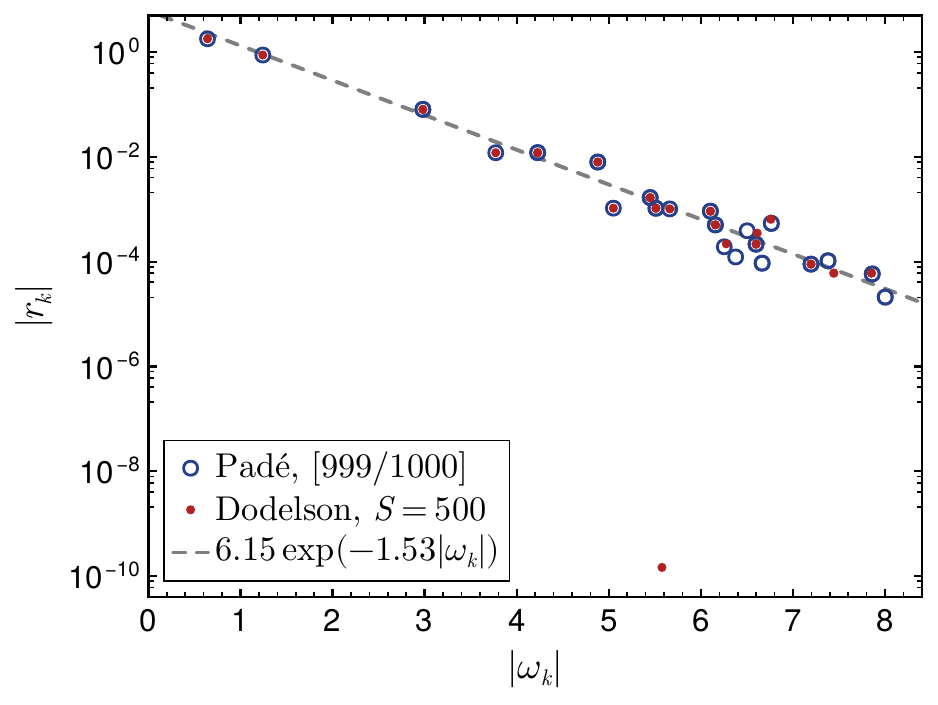}
    \caption{Comparison of amplitude magnitudes for the resonances in \cref{fig:dod-pad} at $\mu = 1/4$. The dashed line shows an exponential fit to the Pad\'{e} data.}
  \label{fig:dodvdm}
\end{center}
\end{figure}

For the Taylor series \eqref{eq:h_widetildeG_short_time_expansion} up to order $t^{2000}$, the two methods agree on approximately the 20 lowest resonances, as exhibited in \cref{fig:dod-pad} for $\mu=1/4$. Here, we construct an order $[999/1000]$ Pad\'e approximant and find the resonances through the roots of the denominator. For the Dodelson method we calculate $2S=1000$ equally spaced function values on the time interval $t \in [0, 1.4]$ which is well inside the radius of convergence. The first 15 resonances agree with each other to $2 \times 10^{-8}$, and the first 20 resonances all agree to better than $4 \times 10^{-3}$.  
The accuracy of the amplitudes can also be estimated by comparing the amplitudes of the resonances using the Vandermonde method (see appendix~\ref{app:Vandermonde}) and the residues using the Pad\'e method. Residues are more sensitive to the continuation. Still, as \cref{fig:dodvdm} for $\mu = 1/4$ illustrates, the agreement is remarkable. The first 12 residues agree up to $3 \times 10^{-10}$. A numerical fit to the Pad\'{e} results gives $\abs{r_k} \approx 6.15 \, \exp(-1.53 \abs{\omega_k})$.

\begin{figure}[!t]
\begin{center}
    \includegraphics[width=0.5\textwidth]{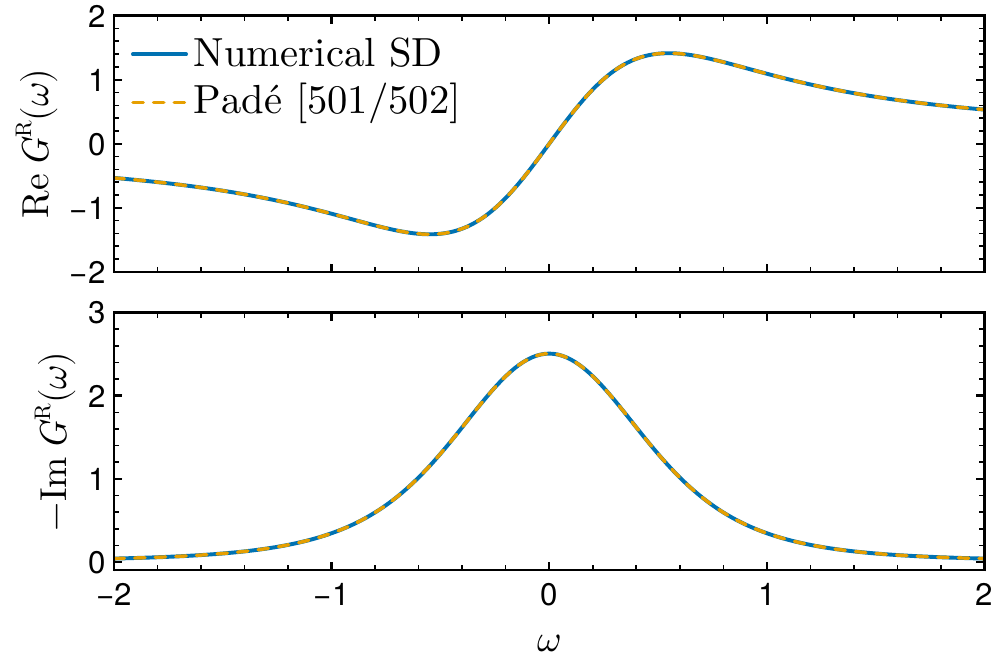}
    \caption{Comparison of the numerical SD solutions and an order $[501/502]$ Pad\'{e} approximant of the retarded Green's function in frequency space, with $q=4$, $J=1$, and $\mu=1/10$.}
    \label{fig:GR_omega_SD_Pade_comparison}
\end{center}
\end{figure}

\begin{figure}[!t]
\begin{center}
    \begin{subfigure}[b]{0.46\textwidth}
        \includegraphics[width=\textwidth]{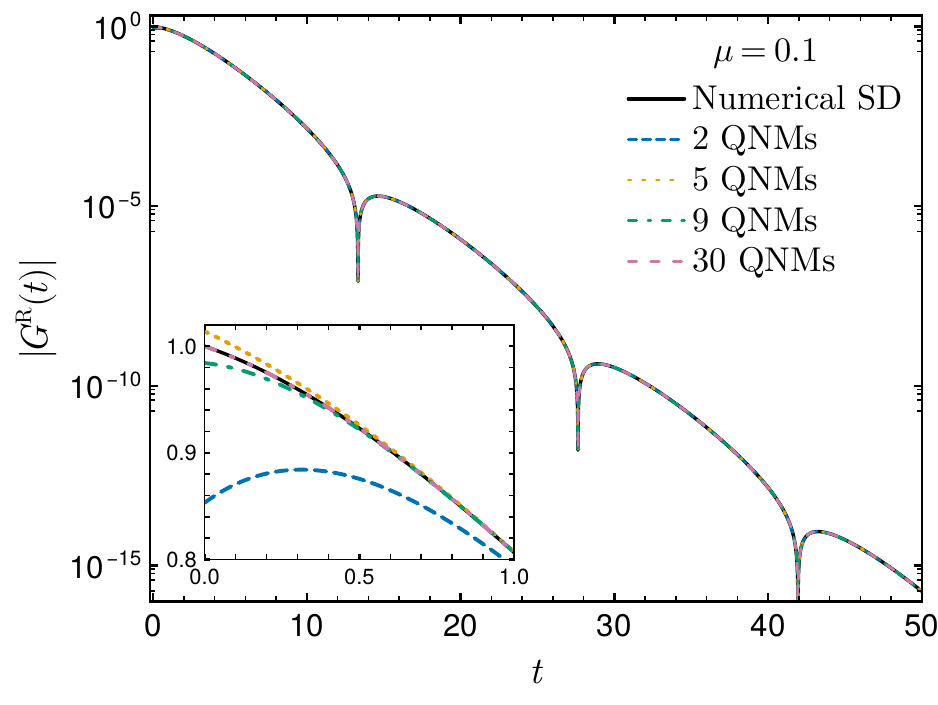}
        \subcaption{$\mu=0.1$}
    \end{subfigure}
    \hfill
    \begin{subfigure}[b]{0.46\textwidth}
        \includegraphics[width=\textwidth]{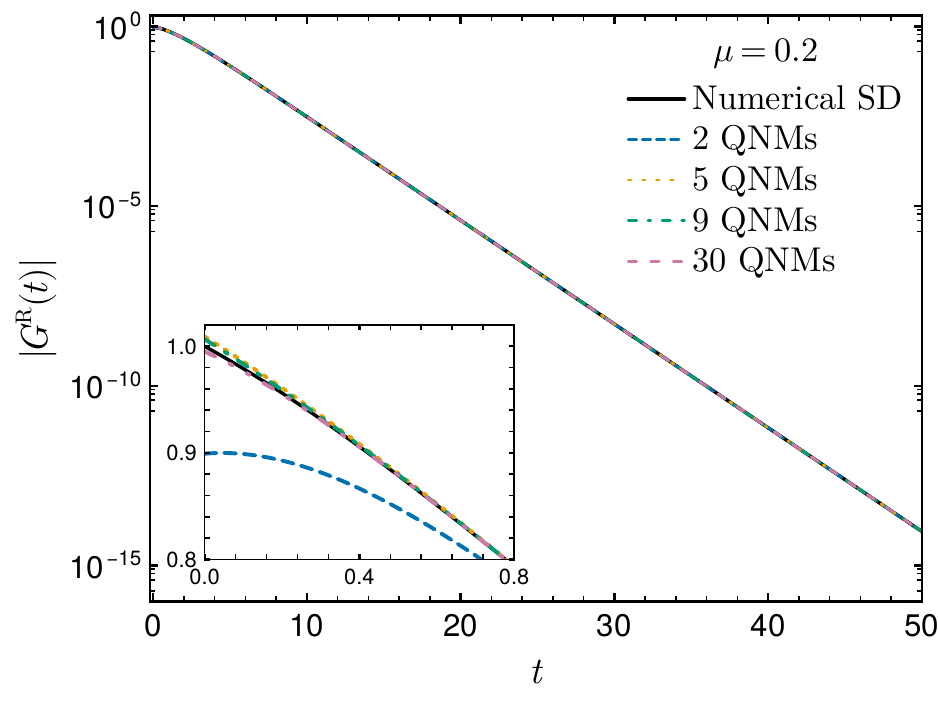}
        \subcaption{$\mu=0.2$}
    \end{subfigure}
    \caption{Time-domain comparison of the numerical SD solutions and the QNM expansion with  $M=2,5,9,30$ modes obtained from an order $[999/1000]$ Pad\'{e} approximant.}
    \label{fig:GR_t_SD_Pade_comparison}
\end{center}
\end{figure}

A separate check is to compare the resonance expansion directly to the numerical solutions of the SD equations. To illustrate the convergence of the Pad\'e continuations, we compare
a $[501/502]$  Pad\'e approximant to the solution of the SD equations. In \cref{fig:GR_omega_SD_Pade_comparison} we show the retarded Green's function along the real frequency axis at $\mu = 1/10$, which exhibits a remarkable agreement.  In \cref{fig:GR_t_SD_Pade_comparison}, we show a  comparison of the numerical SD solutions in the time domain (black curve)
with a truncated QNM expansion of the Green's function up to a given number of the lowest resonances, obtained from an order $[999/1000]$ Pad\'{e} approximant. We conclude that a small number of resonances already gives a very good approximation of the exact SD Green's function.
The reason is that, as is the case for $\mu=0$ \cite{Dodelson:2024atp}, the amplitudes decay exponentially as a function of $|\omega_k|$, see \cref{fig:dodvdm}.

We have checked that the precision increases as the approximant order increases. Moreover, we note that small residues occurring in the Pad\'e method require particular care. A common phenomenon is that there are nearly coincident pole--zero pairs $(\omega_k, \zeta_k)$ so that $|\zeta_k - \omega_k| \ll 1$ for some $k$. Then the rational approximant of the Green's function reads $G_{[(M-1)/M]}^{\mathrm{R}}(\omega) = (\omega-\zeta_k) \mathcal{G}(\omega) / (\omega - \omega_k)$ for some rational function $\mathcal{G}(\omega)$ regular at $\omega_k$. The residue is then  given by $r_k = (\omega_k - \zeta_k) \mathcal{G}(\omega_k)$, so that $\abs{r_k} \ll 1$. These nearly canceling pairs are called Froissart doublets, which may arise due to the Pad\'e order, numerical error, and the presence of branch cuts. A brief discussion can be found in Refs.~\cite{Falcao:2020lxk,doi:10.1137/110853236,Baker_Graves-Morris_1996}. In practice, we need to exclude the Froissart doublets from the  set of reliable QNMs.
On the other hand, in the strong dissipation ($\mu \gg J$) limit, we shall see in \cref{sec:large_mu} that because of pole--zero cancellations only the leading mode $\e^{-\mu t}$ remains.

\section{Quasi-normal modes and their residues}
\label{sec:resonance_results}

\begin{figure}[!t]
\begin{center}
        \includegraphics[width=0.46\textwidth]{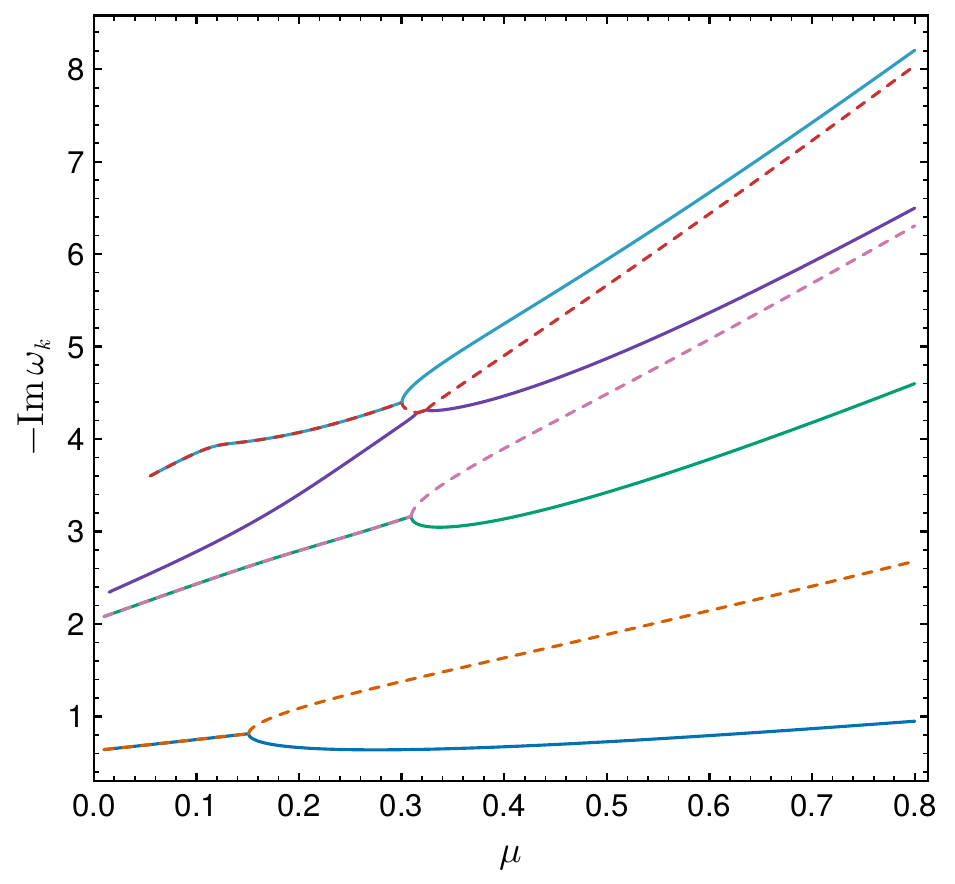}
        \hfill
        \includegraphics[width=0.46\textwidth]{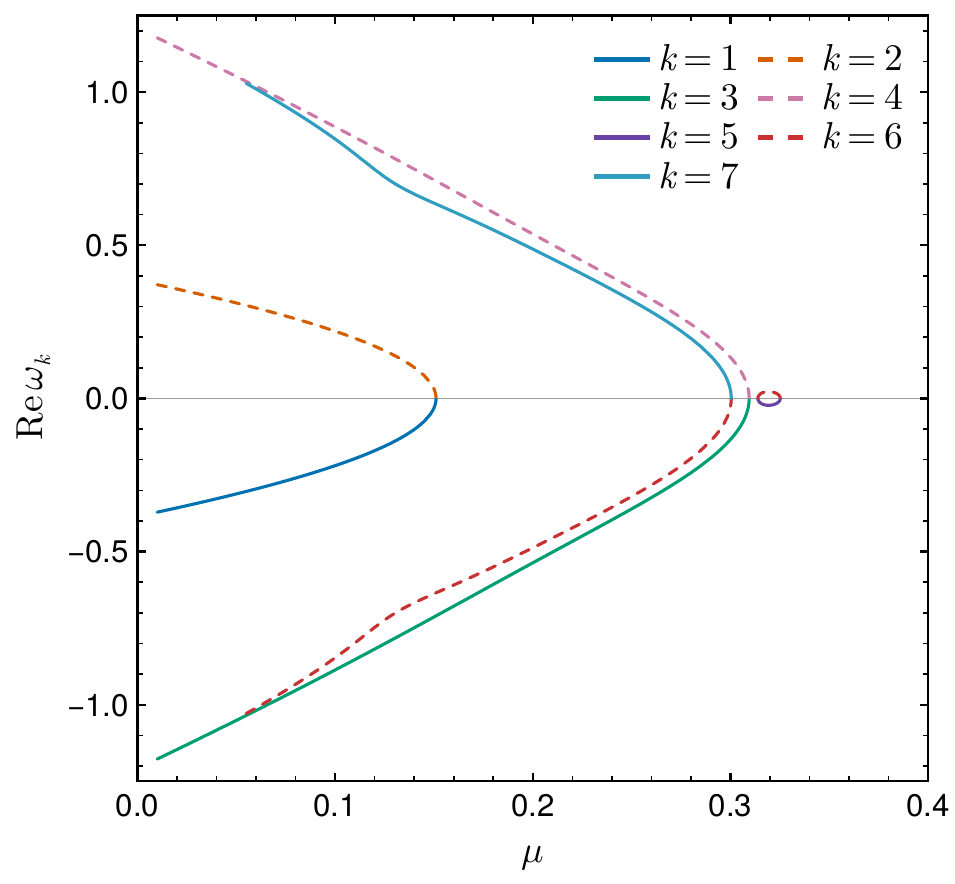}
    \caption{The seven lowest resonances versus $\mu$ for $q=4$ and $J=1$ obtained from an order $[999/1000]$ Pad\'{e} approximant. The left panel shows the decay rates while the right panel exhibits the oscillation frequencies.}
    \label{fig:QNM_5modes_vs_mu}
\end{center}
\end{figure}

\begin{figure}[!t]
\begin{center}
    \includegraphics[width=0.46\textwidth]{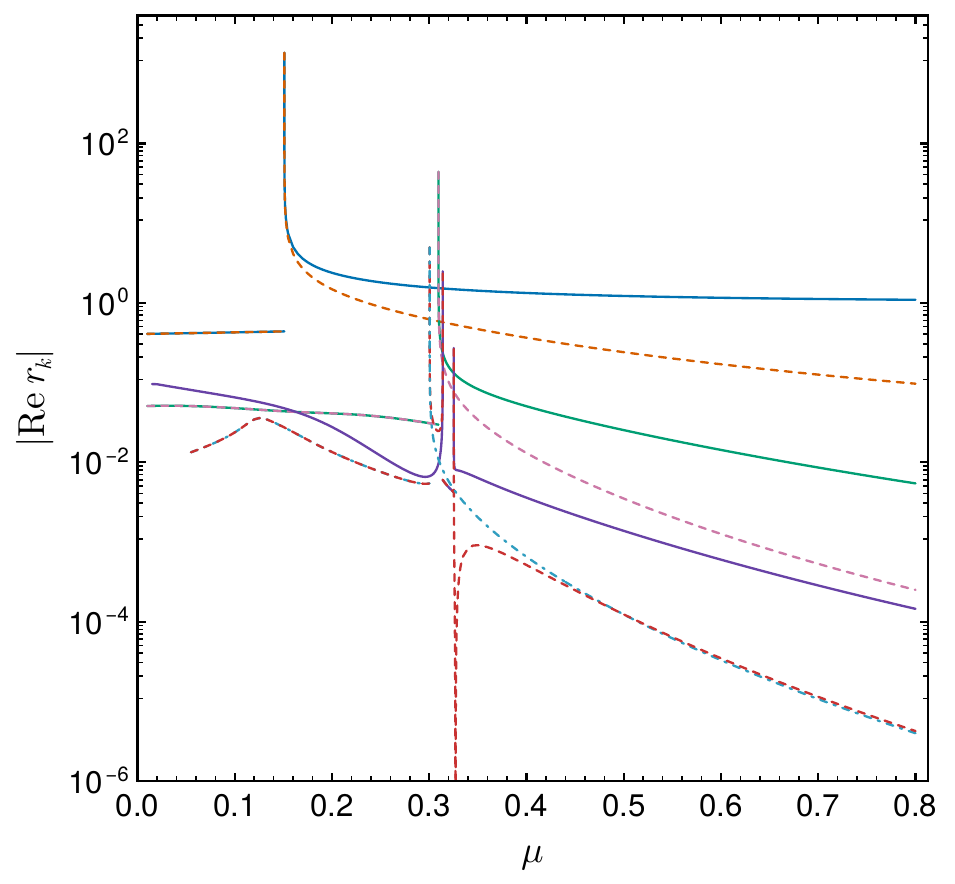}
    \hfill
    \includegraphics[width=0.46\textwidth]{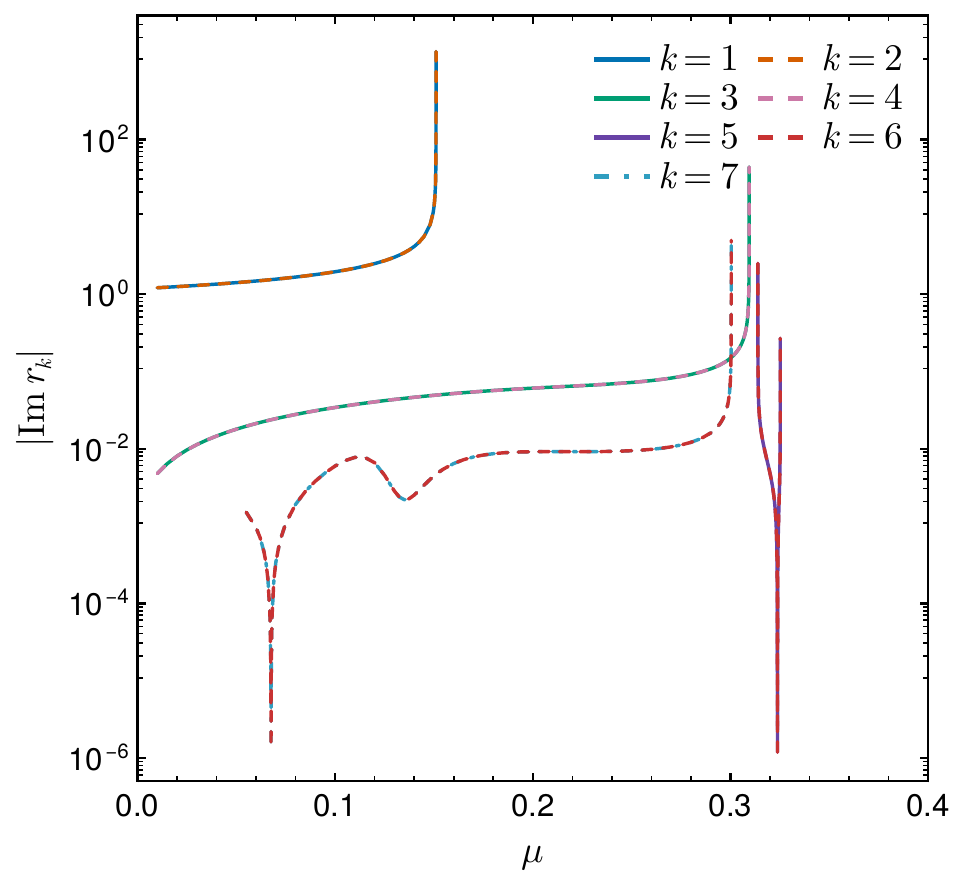}
    \caption{The absolute values of the real and imaginary parts of the amplitudes of the seven lowest resonances as functions of $\mu$ for $q=4$ and $J=1$.
    }
    \label{fig:amp}
\end{center}
\end{figure}

\subsection{\texorpdfstring{$\mu$}{mu}-dependence of the quasi-normal modes}

We now turn to the flow of the quasi-normal modes as the dissipation increases. The numerical results in the following are all computed for $q=4$, $J=1$, and infinite temperature $\beta=0$.
The ordering of the resonances is based on their damping rates $\Gamma_k \equiv - \Im \omega_k$.

In \cref{fig:QNM_5modes_vs_mu}  we present the seven lowest resonances $\omega_k$ versus $\mu$ obtained from an order $[999/1000]$ Pad\'{e} approximant. The result for the lowest-lying mode, $\omega_1$, agrees with the previous results obtained from the numerical fitting of the Green's function \cite{Garcia-Garcia:2022adg}. At weak dissipation, the lowest two resonances are complex and have opposite real parts. The dissipation drives them toward the imaginary axis so that their oscillation frequencies decrease. Near $\mu = 0.151$ the two modes meet at the imaginary axis, giving an exceptional point which indicates a pole collision, at which their frequencies become purely imaginary. As $\mu$ increases further, they repel each other along the imaginary axis, and interestingly, the damping rate of $\omega_1$ first decreases and then increases, which is consistent with the numerical fitting results obtained in~\cite{Garcia-Garcia:2022adg}. We emphasize that the method presented here allows us to unveil the subleading modes and therefore discover the nuanced structure of the resonances. The subleading resonances $\omega_k$ for $k > 2$ show a similar behavior, and interestingly, $\omega_3$ and $\omega_4$ exhibit behavior similar to that of the two leading modes, yielding another exceptional point near $\mu = 0.309$.
The residues $r_k$ in \cref{fig:amp} diverge  near the exceptional points, which will be discussed in more detail below.

\begin{figure}[!t]
\begin{center}
    \includegraphics[width=0.96\textwidth]{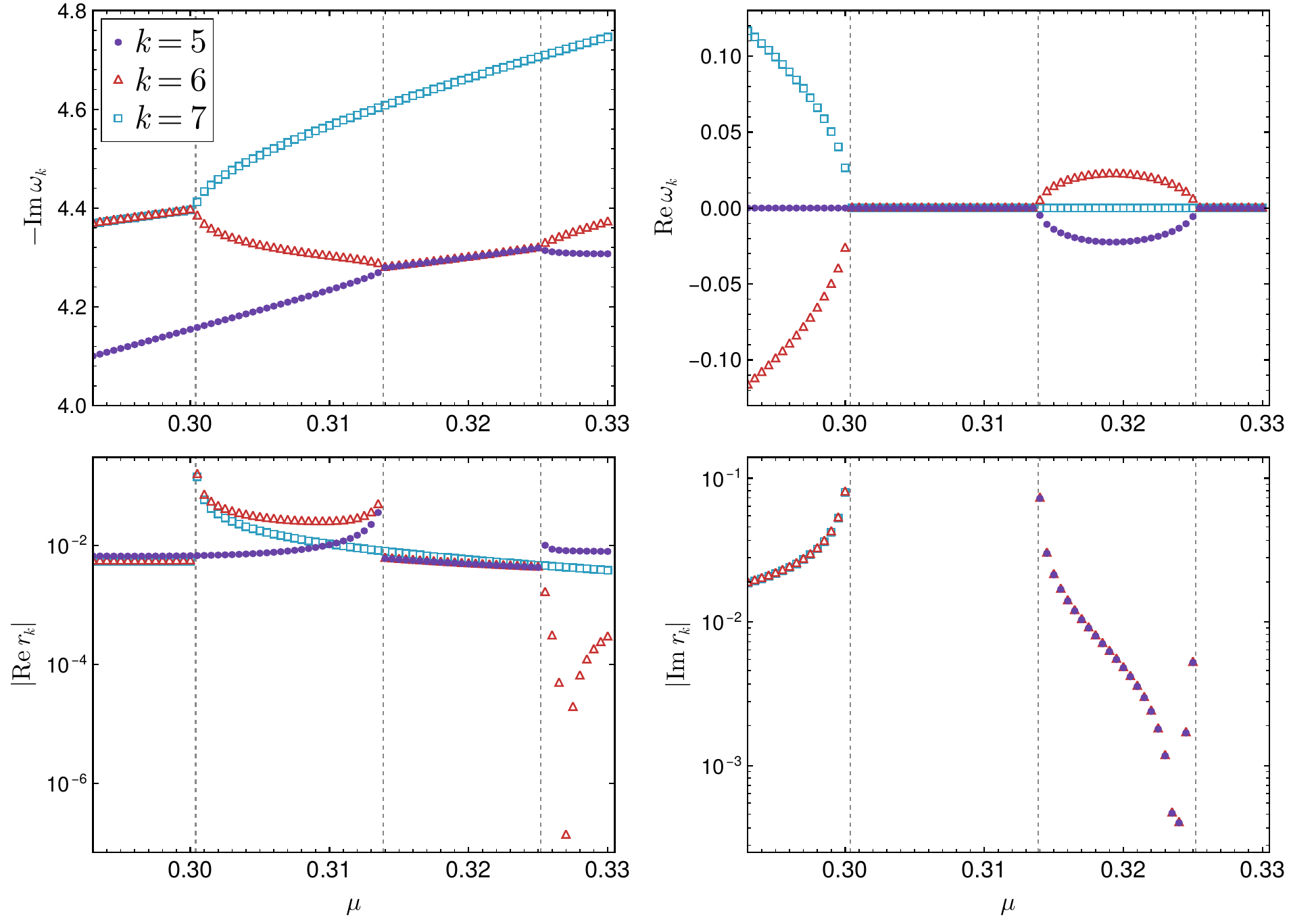}
    \caption{Modes $5, 6$ and $7$ near three pole collisions shown at higher resolution in $\mu$. The upper panels show the decay rates and oscillation frequencies. The lower panels show the magnitudes of the real and imaginary parts of the residues.}
    \label{amp-mag}
\end{center}
\end{figure}

The subleading modes $\omega_5$, $\omega_6$ and $\omega_7$ also show a nuanced behavior as $\mu$ increases. As illustrated by a magnification of the region $\mu \in [0.293, 0.330]$ in \cref{amp-mag}, they exhibit three exceptional points in a small range of $\mu$ so that they collide at the imaginary axis, then move off the axis, and finally move back to the imaginary axis to produce a new collision. 

\subsection{Exceptional points}

The collision of two simple complex poles at the imaginary axis to become two purely decaying modes is referred to as an exceptional point (EP). The behavior of a pair of resonances near an exceptional point $\mu_c$ is given by
\begin{align}
\label{ansatz_modes}
\omega_1 & = \omega_0 + c \sqrt{\mu_c-\mu} \, , &
\omega_2 & = \omega_0 - c \sqrt{\mu_c-\mu} \, , & \\
r_1 & = a + \ii \frac{b}{\sqrt{\mu_c-\mu}} \, , &
r_2 & = a - \ii \frac{b}{\sqrt{\mu_c-\mu}} \, . &
\label{ansatz} 
\end{align}
Here $\omega_0$ is purely imaginary with $\Im \omega_0 < 0$, whereas $a$, $b$, and $c$ are real constants. For $\mu < \mu_c$, the two resonances have opposite real parts and identical imaginary parts, satisfying $\omega_2 = - \omega_1^*$ and $r_1 = r_2^*$. On the other hand, for $\mu > \mu_c$, the square root acquires a factor of~$\ii$, and consequently both resonances become purely imaginary while their residues are real numbers, giving two purely decaying modes. The behavior \eqref{ansatz_modes} and \eref{ansatz} can be understood from the exceptional point of the Green's function of a $2\times 2$ matrix, see appendix~\ref{app:excp}.

In \cref{fig:excep} we compare this behavior (red curve) to the $\mu$-dependence of the two lowest resonances (black disks) obtained from the Pad\'e continuation of the perturbative result. The parameter $a$ is fixed by the real part of $r_1$ or $r_2$ for $\mu \to \mu_c$ (from below), the value of $\mu_c$ is found from bisection of an interval around  $\mu_c$, and $b$ follows from
\be
b = -\ii \lim_{\mu \to \mu_c^{-}} \sqrt {\mu_c - \mu} \, r_1 \, .
\ee
 
It is instructive to examine the behavior of the Green's function in the time domain near an EP. A direct calculation gives
\begin{equation}
    G^{\mathrm{R}}(t) = -\ii \theta(t) 2 \e^{- \ii \omega_0 t} \left[
        a \cos(\sqrt{\mu_c - \mu} \, c \, t) 
        + b \frac{\sin(\sqrt{\mu_c - \mu} \, c \, t)}{\sqrt{\mu_c - \mu}}
        + \dots
    \right] \, ,
\end{equation}
where dots denote contributions from other resonances. At the EP we have \cite{Fuchs:2014xhy}
\begin{equation}
    \lim_{\mu \rightarrow \mu_c} G^{\mathrm{R}}(t) = - 2 \ii \theta(t) \e^{-\ii \omega_0 t} (a + b \, c \, t + \dots) \, .
\end{equation}

\begin{figure}[!t]
\begin{center}
    \includegraphics[width=0.45\textwidth]{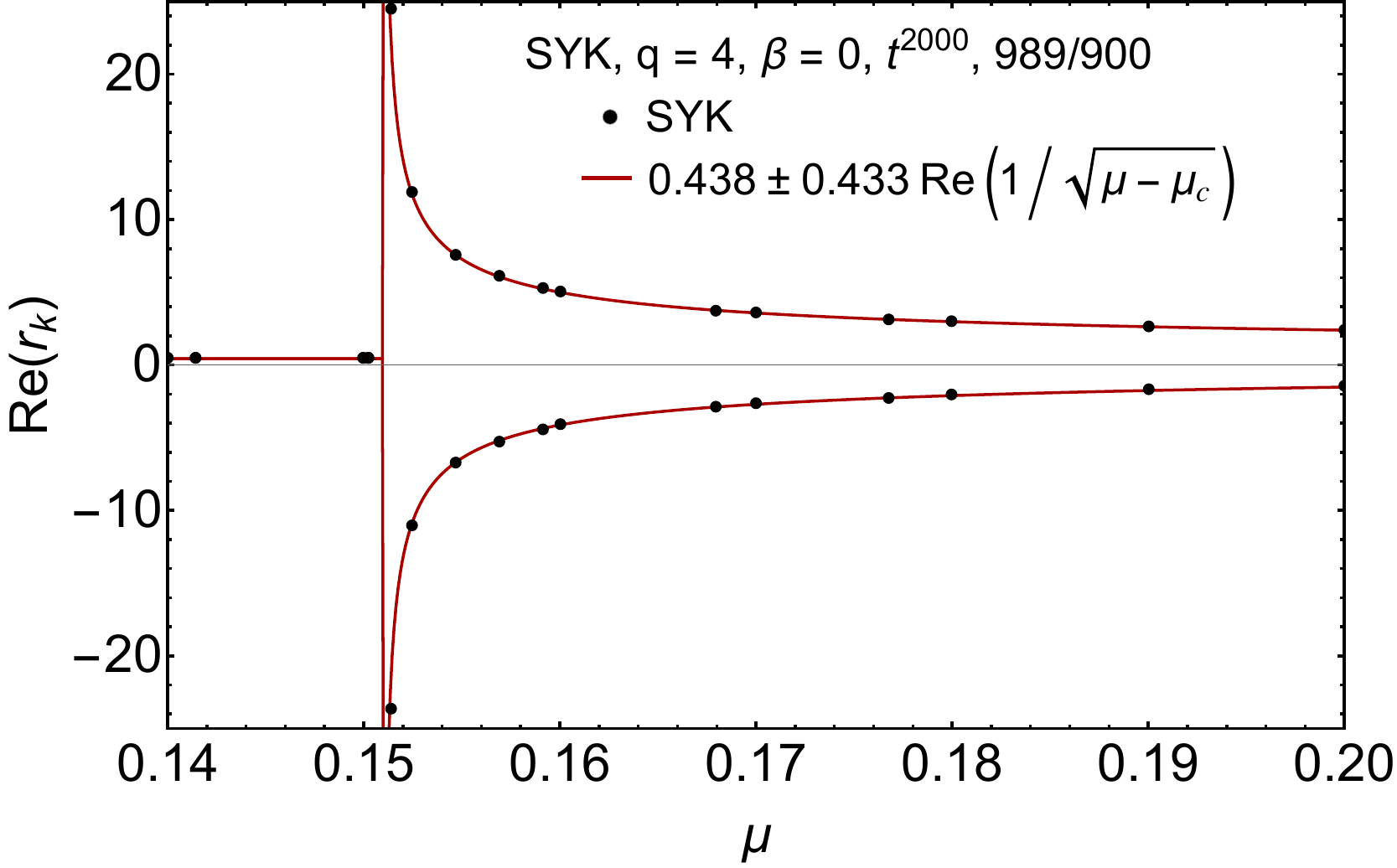}
    \hfill
    \includegraphics[width=0.45\textwidth]{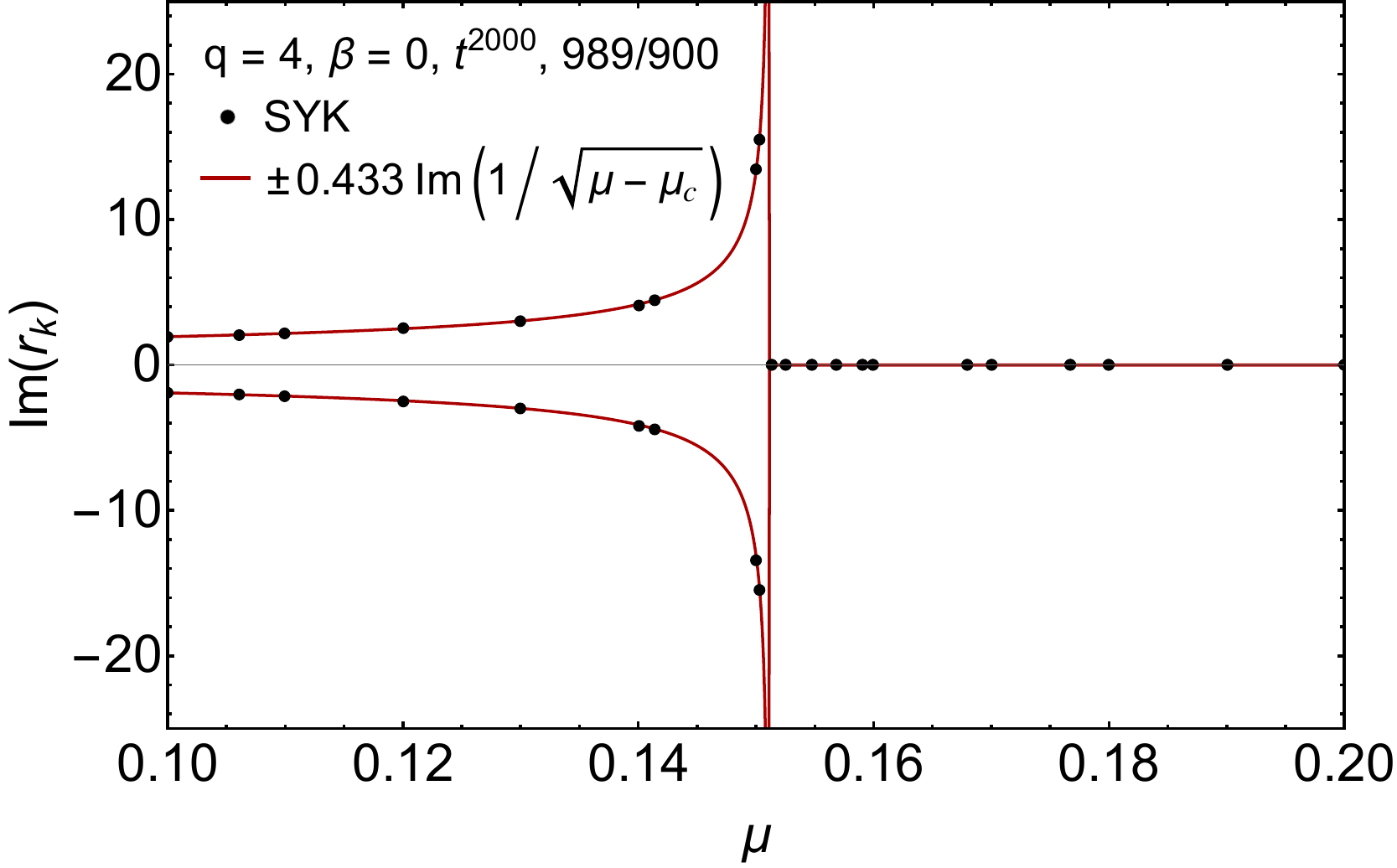}
    \caption{The $\mu$-dependence of the real and imaginary parts of the amplitudes of
    the lowest two resonances (black disks) compared to the ansatz~\eqref{ansatz} (red curves).}
    \label{fig:excep}
\end{center}
\end{figure}

\section{Strong dissipation limit}
\label{sec:large_mu}

\subsection{Pole--zero cancellations}

\begin{figure}[!t]
\begin{center}
    \begin{subfigure}[b]{0.48\textwidth}
        \includegraphics[width=\textwidth]{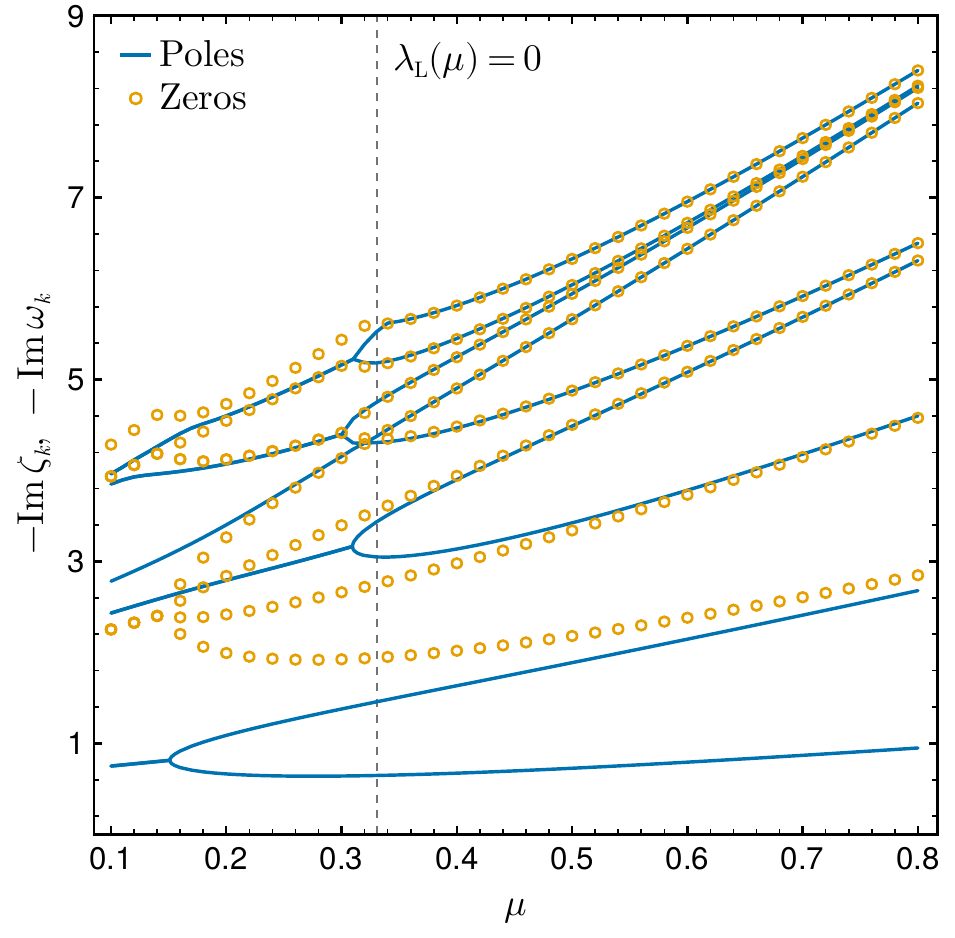}
        \caption{Imaginary parts of poles $\omega_k$ (blue) and zeros $\zeta_k$ (orange) versus $\mu$.}
        \label{fig:10_a}
    \end{subfigure}
    \hfill
    \begin{subfigure}[b]{0.48\textwidth}
        \includegraphics[width=\textwidth]{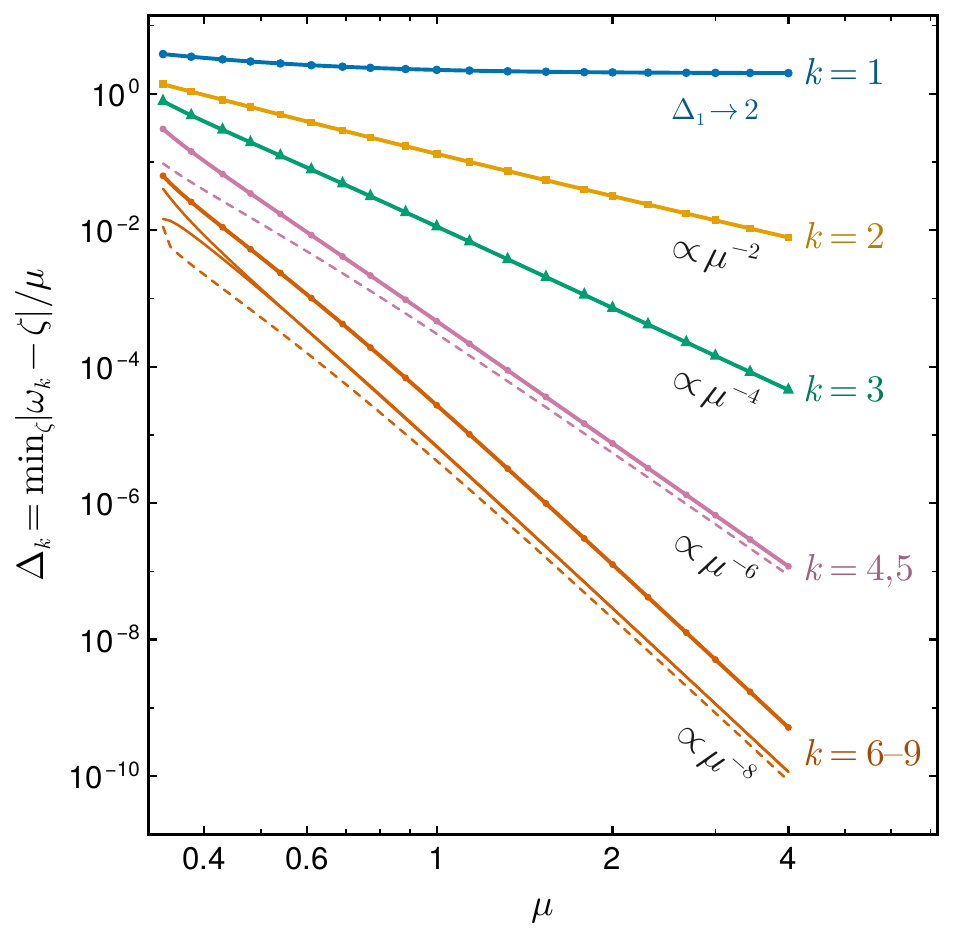}
        \caption{The scaled distance $\Delta_k \equiv \min_{\zeta} \abs{\omega_k - \zeta} / \mu$ versus $\mu$.}
        \label{fig:10_b}
    \end{subfigure}
    \caption{Pole--zero cancellations in the strong dissipation regime. The decaying powers of $\Delta_k$ follow from the large-$\mu$ expansion in appendix~\ref{app:explit}. Only the leading pole $\omega_1$ is not accompanied by a zero in the large-$\mu$ limit. 
    }
    \label{fig:zp}
\end{center}
\end{figure}

When the SYK interaction term is switched off ($J=0$), the Green's function is exactly solved by
\be
    G^{\rm{R}}(\omega) = \frac 1{\omega + \ii \mu} \, .
\ee
In this limit, the system is integrable, and has a vanishing Lyapunov exponent. The Pad\'e approximant approaches this limit by the cancellation of poles and zeros. In \cref{fig:10_a} we show the $\mu$-dependence of the imaginary parts of the first nine zeros and poles of the Pad\'e approximant. The system is non-chaotic when the zeros and poles depend smoothly on $\mu$, i.e., no pole collisions (EPs) occur.\footnote{
    Interestingly, Liouvillian EPs also occur in an exactly solvable and disorder-free variant of the Lindblad SYK model~\cite{Ozaki:2026eei}. The relation between EPs and quantum chaos therefore needs further investigations in other models.
} According to \cite{Garcia-Garcia:2024tbd}, the Lyapunov exponent vanishes at $\mu \approx 0.3306$ (vertical dashed line). Indeed, there are no intersections to the right of this line. Note that only the lowest resonance is not canceled by a zero. 

To quantify the pole--zero cancellations, we consider their separation distances in the complex frequency plane, defined by $\Delta_k = \min_{\zeta} \abs{\omega_k - \zeta} / \mu$, see \cref{fig:10_b}. 
Since the lowest resonance has no accompanying zero, $\Delta_1$ at large $\mu$ is determined by the spacing of the lowest two modes and is equal to
$\lim_{\mu \rightarrow \infty} \Delta_1 = 2$. On the other hand, with $\varepsilon \equiv J^2 / (4 \mu^2) \ll 1$, the others have vanishing separations for large $\mu$
\begin{align}
    \Delta_2 & \sim \frac{\varepsilon}{2} \, , 
    & \Delta_3 & \sim \frac{3 \varepsilon^2}{16} \, , 
    & \Delta_4 & \sim \frac{\varepsilon^3}{32} \, , 
    & \Delta_5 & \sim \frac{3\varepsilon^3}{128}  \, , 
    \nonumber \\
    \Delta_6 & \sim \frac{\varepsilon^4}{512} \, , 
    & \Delta_7 & \sim \frac{\varepsilon^4}{512} \, ,
    & \Delta_8 & \sim \frac{9\varepsilon^4}{1024} \, ,
    & \Delta_9 & \sim \frac{3\varepsilon^4}{2048} \, ,
    \quad \dots
\end{align}
This indicates that all the subleading modes vanish in the strong dissipation limit $\varepsilon \rightarrow 0$, and is consistent with \cref{fig:10_b}.

\subsection{Large-\texorpdfstring{$\mu$}{mu} expansion}

From \cref{fig:10_a} we see that the leading terms of the resonances are
\begin{equation}
    \omega_k^{(0)} = - \ii (2k-1) \mu \, , \quad k = 1, 2, \dots \quad (\mu \gg J) \, .
\end{equation}
Moreover, there is a degeneracy pattern $1, 1, 1, 2, 4, 8,17, \dots$.
The subleading corrections and the degeneracy can be understood from the large-$\mu$ expansion, with perturbative parameter $\varepsilon \equiv J^2 / (4\mu^2) \ll 1$.
Defining the dimensionless scaled time $x \equiv \mu t$ and $\mathsf{C}(x) \equiv \widetilde{G}(x / \mu)$, the SD equation~\eqref{eq:reduced_SD} becomes
\begin{equation} \label{eq:SD_large_mu}
    \mathsf{C}'(x) = - 2^{4-q} \varepsilon \int_0^x \e^{-(q-2) y} [\mathsf{C}(y)]^{q-1} \mathsf{C}(x-y) \dd{y} ,
    \quad 
    \mathsf{C}(0) = 1 \, .
\end{equation}
We focus on the $q=4$ case and carry out the perturbative expansion at fixed $x$ as $\varepsilon \rightarrow 0$
\begin{equation}
    \label{eq:large_mu_C_expansion}
    \mathsf{C}(x) = \sum_{n=0}^{\infty} \varepsilon^n \mathsf{c}_n(x) \, , \qquad
    [\mathsf{C}(x)]^{3} = \sum_{n=0}^{\infty} \varepsilon^n \mathsf{d}_n(x) \, , \qquad
    \mathsf{d}_n(x) = \sum_{i+j+k=n} \mathsf{c}_i(x) \mathsf{c}_j(x) \mathsf{c}_k(x) \, .
\end{equation}
The boundary condition imposes $\mathsf{c}_0(x) = \mathsf{d}_0(x) = 1$. Substitution into the SD equation \eqref{eq:SD_large_mu} yields
\be
    \label{eq:large_mu_cn_recursion}
    \dv{\mathsf{c}_n(x)}{x} = - \sum_{i+j = n-1} \int_0^x \e^{-2y} \mathsf{d}_i(y) \mathsf{c}_j(x-y) \dd{y} ,
    \quad
    \mathsf{c}_n(0) = 0 \, ,
    \quad
    (n \geq 1) \, .
\ee
At first order in $\varepsilon$ we have
\begin{equation}
    G^{\mathrm{R}}(x/\mu) = - \ii \theta(x) \biggl[
        \biggl(1 + \frac{\varepsilon}{4} - \frac{x \varepsilon}{2}\biggr) \e^{-x}
        - \frac{\varepsilon}{4} \e^{-3x} + O(\varepsilon^2)
    \biggr] \, .
\end{equation}
In appendix~\ref{app:explit}  we give explicit results for  low-lying coefficients.
%

\subsection{Decay rates and level splittings}

Each iteration of the recursion relation \eqref{eq:large_mu_cn_recursion} produces a polynomial multiplying an exponential. We can therefore organize the coefficients $\mathsf{c}_{n}(x)$ as 
\begin{equation}
    \mathsf{c}_n(x) = \sum_{m=0}^{n} \mathsf{P}_{n,m}(x) \e^{-2mx} \, ,
\end{equation}
where $\mathsf{P}_{n,m}(x)$ is a polynomial in $x$ whose degree satisfies $\deg \mathsf{P}_{n,m} \leq n - m$. Using equation~\eqref{eq:large_mu_C_expansion}, the large-$\mu$ expansion of the Green's function can therefore be written as
\begin{align}
    \label{eq:large_mu_G_written_as_F}
    G^{\mathrm{R}}(x/\mu) & = - \ii \theta(x) \sum_{m=0}^{\infty} \e^{-(2m+1) x} \mathsf{F}_m(x, \varepsilon) \, , 
    \\
    \label{eq:large_mu_F}
    \mathsf{F}_m(x, \varepsilon) & = \sum_{n \geq m} \varepsilon^n \mathsf{P}_{n,m}(x) \, .
\end{align}
See appendix~\ref{app:explit} for explicit results for the lowest four $\mathsf{F}_k(x,\varepsilon)$.
From the reorganized expansion \eqref{eq:large_mu_G_written_as_F}, we immediately find that the leading terms of the QNMs are simply $\omega_k^{(0)} = - \ii (2k-1) \mu$. To find the corrections in $\varepsilon$, we consider the resonance expansion
\begin{equation} \label{eq:large_mu_QNM}
    G^{\mathrm{R}}(x/\mu) = - \ii \theta(x) \sum_{k=1}^{\infty} r_{k}(\varepsilon) \e^{-\ii \mu^{-1}\omega_k(\varepsilon) x} \, , 
    \qquad
    \frac{\ii}{\mu} \omega_k(\varepsilon) = (2k-1) + \delta_{k}(\varepsilon) \, .
\end{equation}
For simplicity, we first consider the non-degenerate case which applies to levels $k = 1, 2, 3$, so that we suppress the branch index if there is a degeneracy at level $k$. Comparing \cref{eq:large_mu_QNM} with \cref{eq:large_mu_G_written_as_F} gives the relation
\begin{equation} \label{eq:F_QNM_form}
    \mathsf{F}_{k-1}(x, \varepsilon) = r_{k}(\varepsilon) \e^{-x \delta_{k}(\varepsilon)} \, .
\end{equation}
Since $\partial_x \log \mathsf{F}_{k-1}(x, \varepsilon) = - \delta_{k}(\varepsilon)$, we obtain
\begin{align}
    \omega_k(\varepsilon) & = - \ii(2k-1) \mu + \ii \mu \partial_{x} \log \mathsf{F}_{k-1}(x, \varepsilon) \, , \\
    r_k(\varepsilon) & = \mathsf{F}_{k-1}(x=0, \varepsilon) \, .
\end{align}
Explicit results for the first three  resonances and amplitudes are given in appendix~\ref{app:explit}.

\begin{figure}[!t]
\begin{center}
    \begin{subfigure}[b]{0.45\textwidth}
        \includegraphics[width=\textwidth]{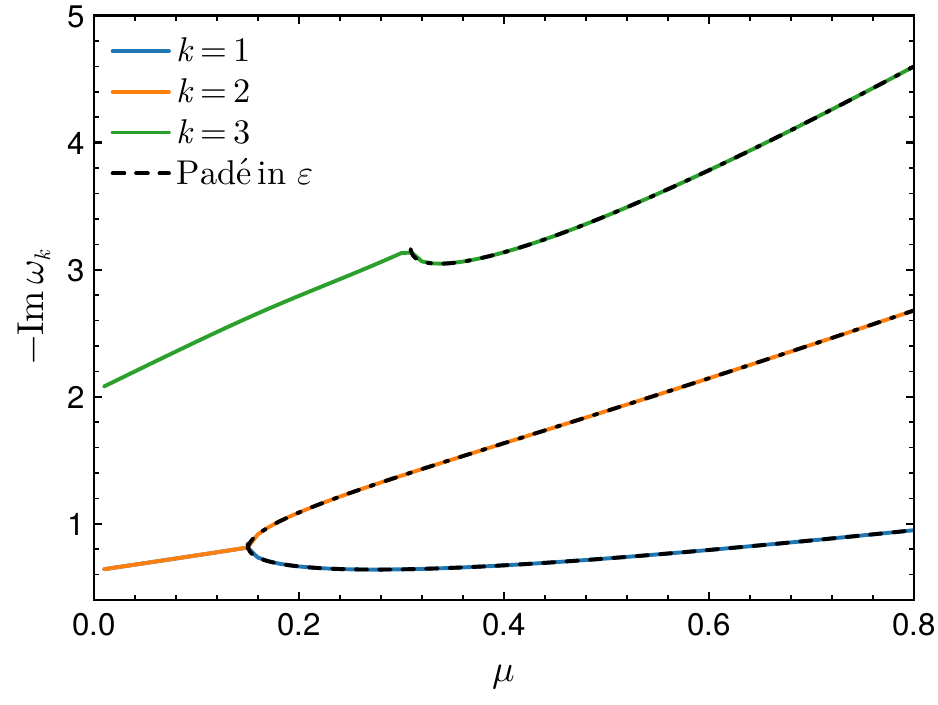}
        \caption{Decay rates.}
    \end{subfigure}
    \hfill
    \begin{subfigure}[b]{0.45\textwidth}
        \includegraphics[width=\textwidth]{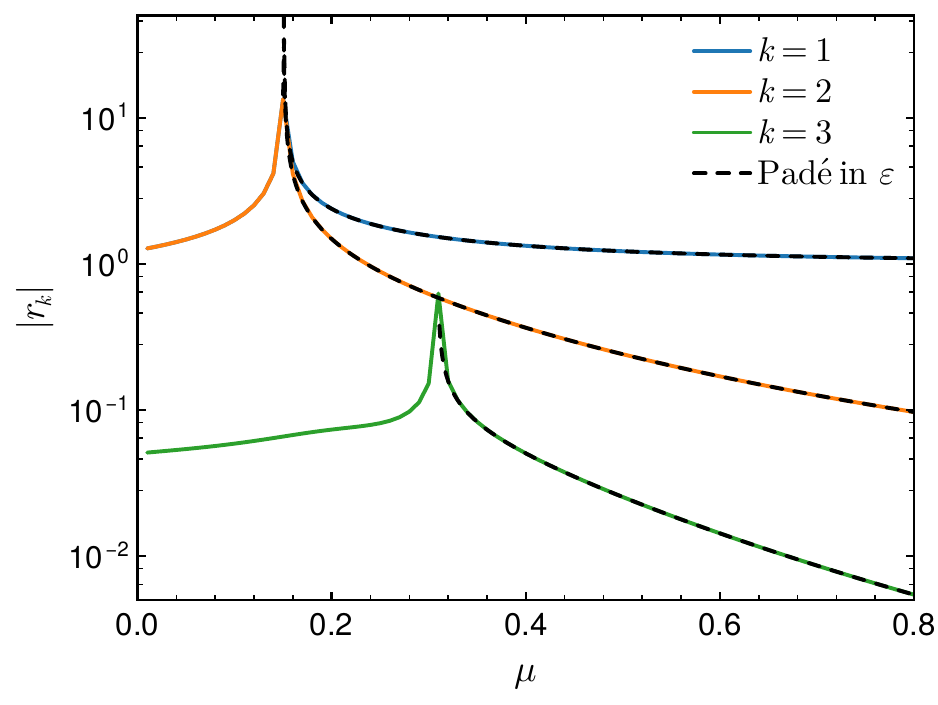}
        \caption{Residue magnitudes.}
    \end{subfigure}
    \caption{Comparison of the low-lying decay rates and residue magnitudes. Colored solid curves show the results obtained from perturbation theory in \cref{sec:analytic_by_Pade}. Black dashed curves exhibit the large-$\mu$ diagonal Pad\'{e} approximants in $\varepsilon$ of orders $[30/30]$, $[29/29]$, and $[28/28]$ for levels $1, 2$, and $3$, respectively.}
    \label{fig:large_mu_Pade_low_lying_modes}
\end{center}
\end{figure}

We are able to expand the series up to order $\varepsilon^{60}$. These series are divergent for $\mu/J \lesssim 0.44$. To extend the expansion beyond its disk of convergence, we construct diagonal Pad\'{e} approximants in $\varepsilon$ for the dimensionless frequencies $\ii \omega_k / \mu$ and also the residues $r_{k} / \varepsilon^{k-1}$, respectively. Since we construct Pad\'{e} approximants of the individual resonances $\omega_k$ using their large-$\mu$ series expansions, in this way we directly obtain the resonances as functions of $\mu$. On the other hand, in \cref{sec:analytic_by_Pade} we instead construct Pad\'{e} approximants of the Green's function at fixed $\mu$. The results for the low-lying modes are presented in \cref{fig:large_mu_Pade_low_lying_modes}. The Pad\'{e} approximants successfully recover the results obtained in \cref{sec:analytic_by_Pade} but only up to the exceptional points. 

The corrections to the degeneracies of the large-$\mu$ expansion of the higher resonances can also be worked out. This is a complicated calculation that is detailed in appendix~\ref{app:explit}. The degeneracy counting has a simple explanation which we briefly illustrate here. Due to the cubic SYK interaction term at $q=4$, at level $k \geq 1$ its leading decay rate must be related to three lower-lying levels $\omega_a, \omega_b, \omega_c$ with the level indices $1 \leq a \leq b \leq c < k$ satisfying the relation $\omega_k^{(0)} = \omega_{a}^{(0)} + \omega_{b}^{(0)} + \omega_{c}^{(0)}$. Using $\omega_k^{(0)} = -\ii(2k-1)\mu$ this reduces to the simple relation $k=a+b+c-1$. Thus, for levels $k=2$ and $k=3$ there is only one such combination, namely $(a,b,c)=(1,1,1)$ and $(a,b,c)=(1,1,2)$, respectively. At level $k=4$, however, we have two combinations $(1,1,3)$ and $(1,2,2)$, which explains the degeneracy 2. As we further increase the level index $k$, we must also take the degeneracy of the combinations into account. For example, at $k=5$ we have just 3 combinations $(1,1,4)$, $(1,2,3)$ and $(2,2,2)$. However, since the degeneracy of $(1,1,4)$ is 2, at level $k=5$ we have degeneracy 4. These counting rules give us the degeneracy $17$ at level $k=7$.\footnote{
    To give a more complicated example, we consider level $k=8$, corresponding to the number of combinations $(a, b, c)$ with $a+b+c=9$ and $1 \leq a \leq b \leq c < 8$. There are $17$ of $(1,1,7)$, 
    $8$ of $(1,2,6)$, 
    $4$ of $(1,3,5)$, 
    $3$ of $(1,4,4)$,
    $4$ of $(2,2,5)$,
    $2$ of $(2,3,4)$,
    and $1$ of $(3,3,3)$.
    Summing these together gives degeneracy $39$ at level $8$. 
}

We note that residues at level $k$ scale as $r_{k} = O(\varepsilon^{k-1})$, where we suppress the branch index if there is a degeneracy. As $\varepsilon \rightarrow 0$, only the leading resonance survives, while the residues of all higher levels vanish. This accounts for the pole--zero cancellations observed in \cref{fig:10_b}.

\section{The OTOC and the Lyapunov exponent}
\label{sec:Out-of-time-ordered_correlators}

In this section, we calculate the out-of-time-ordered correlator (OTOC) using the established resonance expansion. The simplest way to achieve this is to approximate the Green's function by a small number of low-lying modes obtained from the perturbative expansion, and use this to obtain the Wightman function $G^>$ which allows us to construct the kernel equation.

In the long-time limit $t_1, t_2 \gg 1$, the OTOC $F(t_1, t_2)$ obeys the homogeneous Bethe--Salpeter (ladder) equation \cite{Maldacena:2016hyu,Garcia-Garcia:2024tbd}
\begin{equation}
    F(t_1, t_2) = 
    \int_{\mathbb{R}^2} K(t_1, t_2; t_3, t_4) F(t_3, t_4) \dd{t_3} \dd{t_4} ,
\end{equation}
where the kernel is given by
\begin{align}
    \label{eq:OTOC_kerel}
    K(t_1, t_2; t_3, t_4) & = G^{\mathrm{R}}(t_1 - t_3) G^{\mathrm{R}}(t_2 - t_4) R(t_3 - t_4) \, , \\
    \label{eq:R_time_domain}
    R(t) & = \ii^{q} (q-1) J^2 [G^>(t)]^{q-2} \, .
\end{align}
Here $R(t)$ is called the rung factor and the two retarded Green's functions in the kernel are called the rails. We can make an exponential growth ansatz, with $\lambda$ the trial Lyapunov exponent, 
\begin{equation} \label{eq:F_exp_growth_ansatz}
    F(t_1, t_2) = \e^{\lambda (t_1 + t_2) / 2} f(t_1 - t_2) \, .
\end{equation}
The center-of-mass time term then factors out, leaving a recursion relation for the relative-time mode
\begin{align}
    f(t) &= \int_{-\infty}^{\infty} A(t - t' ; \lambda) g(t') \dd{t'} , 
    \qquad
    g(t) \equiv R(t) f(t) \, , \\
    A(t; \lambda) & = \int_{|t|/2}^{\infty} \e^{-\lambda u} G^{\mathrm{R}}\biggl(u - \frac{t}{2}\biggr) G^{\mathrm{R}}\biggl(u + \frac{t}{2}\biggr) \dd{u} .
\end{align}
In frequency space, the recursion relation for $f$ is simply
\begin{equation} \label{eq:f_recursion_frequency_space}
    f(\omega) = A(\omega; \lambda) g(\omega)
    = G^{\mathrm{R}}\biggl(\omega + \ii \frac{\lambda}{2}\biggr) G^{\mathrm{R}}\biggl(-\omega + \ii \frac{\lambda}{2}\biggr) g(\omega) \, ,
\end{equation}
where we used the frequency space representation of $A$.  This is a linear integral equation for $f(\omega)$, and the Lyapunov exponent is found by tuning $\lambda$ such that it has an eigenvalue equal to~1.
At infinite temperature ($\beta=0$), we have that $G^>(t) =\frac 12 G^{\mathrm{R}}(t) $ for $t>0$, and the retarded Green's function is sufficient to calculate the Lyapunov exponent.

\begin{figure}[t!]
  \centerline{\includegraphics[width=8cm]{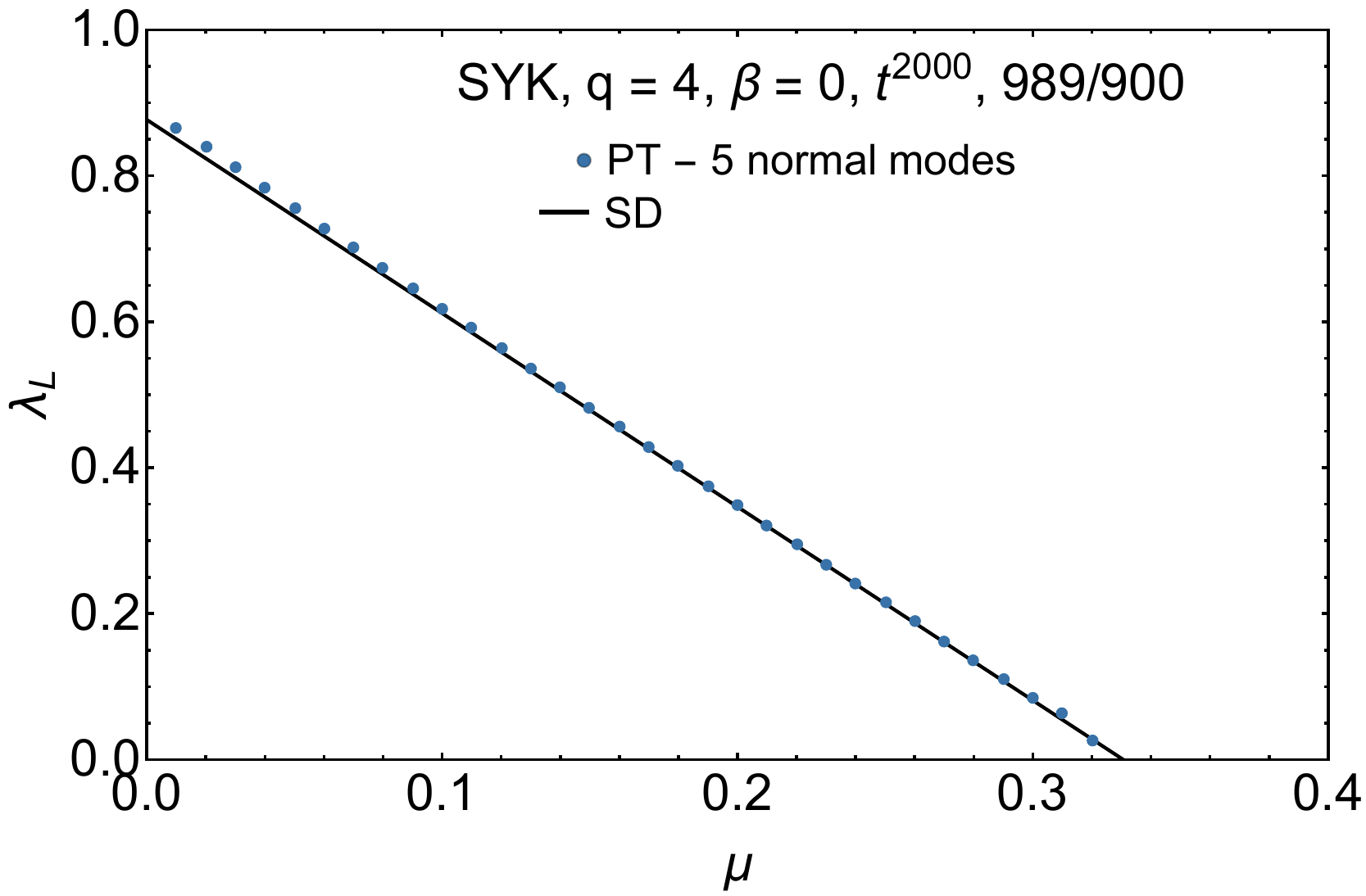}}
  \caption{
    The Lyapunov exponent versus $\mu$ obtained from the perturbative result for the five lowest resonances (blue disks) compared to the result obtained from solving the SD equations (black curve). We conclude that the Lyapunov exponent can be obtained from a perturbative calculation of the Green's function.
    }
  \label{fig:lya}
\end{figure}

As we have seen in \cref{sec:analytic_by_Pade}, an accurate approximation of the Green's function is obtained by just including the five lowest resonances
$
G^{\mathrm{R}}(\omega) \approx \sum_{k=1}^5 r_k / (\omega - \omega_k)
$.
In \cref{fig:lya} we compare the Lyapunov exponent obtained from this Green's function (blue disks) to that obtained from the exact numerical solution of the SD equations (black curve), and find close agreement. In the small dissipative regime $\mu \lesssim 0.04 $ the five-mode approximation overestimates the Lyapunov exponents, and one needs to include more resonances.

However, we still used the nonperturbative solution of the Bethe--Salpeter equation. In the next subsection, we will show that the Bethe--Salpeter equation can also be solved using the resonance expansion.

\subsection{Recursion relations and matching conditions}
\label{subsec:recursion_relation_and_matching_conditions}

Recall that a truncation of $M$ distinct resonances gives a rational approximation of the Green's function
\begin{equation*}
    G^{\mathrm{R}}(\omega) = \sum_{k=1}^{M} \frac{r_k}{\omega - \omega_k} 
    = \frac{P(\omega)}{Q(\omega)}\, , 
\end{equation*}
where
\begin{equation*}
    Q(\omega) = \prod_{k=1}^{M} (\omega - \omega_k) \, ,
    \qquad
    P(\omega) = \sum_{k=1}^{M} r_k \prod_{j \neq k} (\omega - \omega_j)
    = \mathcal{N}_M \prod_{k=1}^{M-1} (\omega - \zeta_k) \, .
\end{equation*}
Here $\mathcal{N}_M \equiv \sum_{k=1}^{M} r_{k} \neq 1$ due to the finite truncation of $M$ resonances, and we assume that $\mathcal{N}_M$ is not zero. $\zeta_{k}$ denote the roots of $P(\omega)$. We now consider using the resonance expansion to solve the OTOC kernel equation \eqref{eq:f_recursion_frequency_space}, wherein the product of two rails can be written as 
\begin{equation}
    G^{\mathrm{R}}(\omega + \ii \lambda / 2) G^{\mathrm{R}}(-\omega + \ii \lambda/2) = 
    \frac{P(\omega + \ii \lambda/2) P(-\omega + \ii \lambda/2)}{Q(\omega + \ii \lambda/2) Q(-\omega+\ii\lambda/2)}
    \equiv \frac{\pi_P(\ii\omega)}{\pi_Q(\ii\omega)} \, ,
\end{equation}
with
\begin{align}
    \label{eq:pi_Q_def}
    \pi_Q(\ii\omega) 
    & \equiv \prod_{k=1}^{M} \bigl(-\omega^2 - a_{\vec{e}_k}^2\bigr) 
    \equiv \sum_{n=0}^{M} \mathsf{q}_n (\ii\omega)^{2n} \, , 
    & a_{\vec{e}_{k}} & \equiv \frac{\lambda}{2} + \ii \omega_k \, , \\
    \label{eq:pi_P_def}
    \pi_P(\ii\omega) 
    & \equiv \mathcal{N}_M^2 \prod_{k=1}^{M-1} \bigl(-\omega^2 - \hat{a}_{\vec{e}_k}^2\bigr) 
    \equiv \sum_{n=0}^{M-1} \mathsf{p}_n (\ii\omega)^{2n} \, , 
    & \hat{a}_{\vec{e}_{k}} & \equiv \frac{\lambda}{2} + \ii \zeta_k \, .
\end{align}
The notation $\vec{e}_k$ will be explained below when constructing the formal solution of the OTOC. Substituting these polynomials into the OTOC eigenvalue problem \eqref{eq:f_recursion_frequency_space} yields $f(\omega) = [\pi_P(\ii\omega) / \pi_Q(\ii\omega)] [R * f](\omega)$. Eliminating $\pi_Q(\ii\omega)$ and transforming back into the time domain, we obtain
\begin{equation} 
    \label{eq:f_diff_eq}
    \pi_Q(\partial_t) f(t) = \pi_P(\partial_t) [R(t) f(t)] \, .
\end{equation}
The main complication arises from the rung factor $R(t)$ on the right-hand side. To solve this differential equation, we must consider an expansion in the lattice of resonances of $f(t)$ for the half line $t > 0$. We then find matching conditions at $t = 0^+$ to obtain a determinant condition for the Lyapunov exponent. 

\begin{figure}[!t]
\begin{center}
    \includegraphics[width=0.45\textwidth]{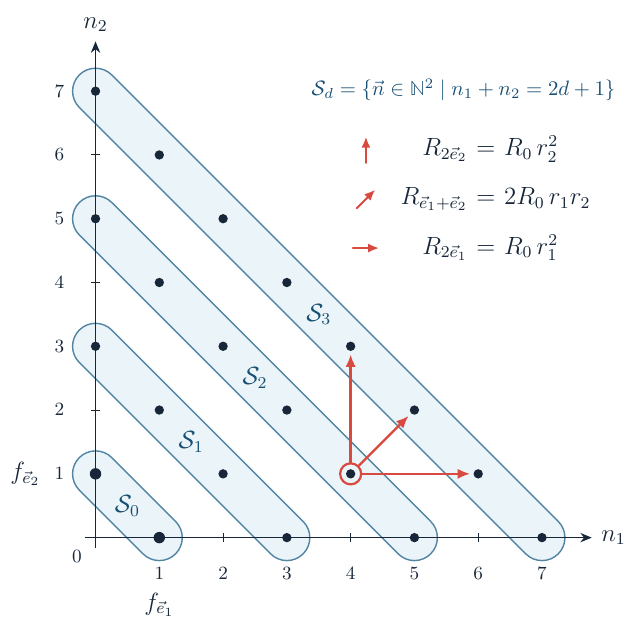}
    \caption{Lattice for two-mode calculation of OTOC.}
    \label{fig:lattice_two_QNMs}
\end{center}
\end{figure}

To be more specific, we first consider the resonance expansion of the rung factor $R(t)$~\eqref{eq:R_time_domain}, which gives
\begin{align}
    R(t) & = R_0 \Biggl(
        \sum_{k=1}^{M} r_k \e^{-\ii \omega_k \abs{t}}
    \Biggr)^{q-2}
    = \sum_{\abs{\vec{m}} = q-2} R_{\vec{m}} \e^{-\ii \vec{m} \cdot \vec{\omega} \abs{t}} \, , \\
    R_{\vec{m}} & = R_0 (q-2)! \prod_{k=1}^{M} \frac{r_{k}^{m_k}}{m_k!} \, ,
    \quad
    R_{0} \equiv - \frac{(q-1)J^2}{2^{q-2}} \, .
\end{align}
Here we introduce the notation $\vec{m} \in \mathbb{N}^{M}$, $\abs{\vec{m}} \equiv \sum_{k=1}^{M} m_k$ and $\vec{m} \cdot \vec{\omega} \equiv \sum_{k=1}^{M} m_k \omega_k$. 
Since $R(t)f(t)$ damps faster than $f(t)$, as $t \rightarrow \infty$ the OTOC equation \eqref{eq:f_diff_eq} reduces to the homogeneous equation $\pi_{Q}(\partial_t) f(t) = 0$, and the solutions are simply the decaying modes $\e^{-a_k \abs{t}}$. At finite times, however, the rung factor $R(t)$ mixes these modes in various ways, and each multiplication of $R$ adds $q-2$ resonances. We therefore write the general solution 
\begin{equation} \label{eq:f_ansatz}
    f(t) = \sum_{d=0}^{\infty} \sum_{\vec{n} \in \mathcal{S}_d} f_{\vec{n}} \e^{- a_{\vec{n}} |t|} \, ,
    \qquad
    a_{\vec{n}} \equiv \frac{\lambda}{2} + \ii \vec{n} \cdot \vec{\omega} \, ,
\end{equation}
expanded in the ``shells'' with different ``depths'' 
\begin{equation} 
    \label{eq:shell_def}
    \mathcal{S}_d \equiv \bigl\{ \vec{n} \bigm| \vec{n} \in \mathbb{N}^{M} \, , |\vec{n}| = 1 + d(q-2) \bigr\} \, .
\end{equation}
At zero depth $d=0$, this gives the homogeneous solution for $t \rightarrow \infty$. Generically, for $t > 0$, substitution into \eqref{eq:f_diff_eq} yields the recursion relations for depth $d \geq 1$
\begin{equation} 
    \label{eq:f_vec_n_ansatz}
    f_{\vec{n}} = \frac{\pi_P(a_{\vec{n}})}{\pi_Q(a_{\vec{n}})} \sum_{\abs{\vec{m}} = q-2} R_{\vec{m}} f_{\vec{n} - \vec{m}} \, , 
    \quad
    \abs{\vec{n}} > 1 \, .
\end{equation}
Figure~\ref{fig:lattice_two_QNMs} illustrates the ansatz \eqref{eq:f_ansatz} and this recursion relation for two QNMs. Schematically, we can keep performing the iteration to write this linear recursion relation as $f_{\vec{n}} = \sum_{k=1}^{M} T_{\vec{n}, \vec{e}_k} f_{\vec{e}_k}$ with $\vec{e}_k$ the unit vectors on $\mathbb{N}^{M}$, so that all the modes with nonzero depths can be obtained from the modes $f_{\vec{e}_k}$ at the shallowest shell. To solve for $f_{\vec{e}_k}$ and the Lyapunov exponent, we need to consider the matching condition at $t=0^+$. 

For an even function $f(t) = f(|t|)$ which is smooth for $t > 0$, we have the relation
\begin{equation} \label{eq:f_abs_t_derivative}
    f^{(2n)}(t) = \bigl[f^{(2n)}(t)\bigr]_{\rm{reg}} + 2 \sum_{p=0}^{n-1} f^{(2n-2p-1)}(0^+) \delta^{(2p)}(t) \, . 
\end{equation}
Substituting the ansatz \eqref{eq:f_ansatz} into the OTOC equation \eqref{eq:f_diff_eq}, the regular part vanishes automatically due to the recursion relations \eqref{eq:f_vec_n_ansatz}, while requiring the coefficients of $\delta^{(2\ell)}(t)$ to vanish yields
\begin{equation} \label{eq:delta_2l_t_constraints}
    \sum_{n=\ell+1}^{M} \mathsf{q}_{n} f^{(2(n-\ell)-1)}(0^+)
    -
    \sum_{n=\ell+1}^{M-1} \mathsf{p}_{n} (R f)^{(2(n-\ell)-1)}(0^+) = 0 \, ,
    \quad
    0 \leq \ell \leq M-1 \, .
\end{equation}
Using the linear relation $f_{\vec{n}} \equiv \sum_{k=1}^{M} T_{\vec{n}, \vec{e}_k} f_{\vec{e}_k}$, we define a matrix $\mathcal{E}$ whose elements are
\begin{equation} 
    \label{eq:E_lk_elements}
    \mathcal{E}_{\ell k} \equiv 
    \sum_{n=\ell+1}^{M} \mathsf{q}_n 
    \sum_{d=0}^{\infty} \sum_{\vec{s} \in \mathcal{S}_d} T_{\vec{s}, \vec{e}_k} (-a_{\vec{s}})^{2(n-\ell) - 1}
    -
    \sum_{n=\ell+1}^{M-1} \mathsf{p}_n
    \sum_{d=1}^{\infty} \sum_{\vec{s} \in \mathcal{S}_d} \sum_{\abs{\vec{m}}=q-2} R_{\vec{m}} T_{\vec{s} - \vec{m}, \vec{e}_k} (-a_{\vec{s}})^{2(n-\ell) - 1} \, .
\end{equation}
Here $0 \leq \ell < M$ and $1 \leq k \leq M$. The relations \cref{eq:delta_2l_t_constraints} then become a set of linear equations for $\{f_{\vec{e}_k}\}$,
\begin{equation}
    \sum_{k=1}^{M} \mathcal{E}_{\ell k} f_{\vec{e}_k} = 0 \, .
\end{equation}
Note that $\mathcal{E}$ is a square matrix, and the matrix elements only depend on the quasi-normal mode data $(\omega_k, r_k)$ and the Lyapunov exponent $\lambda_{\mathrm{L}}$. The existence of solutions for $\{f_{\vec{e}_k}\}$ gives the equation
\begin{equation}
    \det\mathcal{E}(\lambda_{\mathrm{L}}) = 0 \, ,
\end{equation}
whose largest real root gives the Lyapunov exponent. This equation is equivalent requiring that the largest eigenvalue of the reduced OTOC kernel equal unity. It directly provides the Lyapunov exponent in terms of the resonance data. We will demonstrate this construction in more detail for $M=1$ and $M=2$ in the next two subsections.

\subsection{One-mode calculation}
\label{subsec:one_mode_calculation}

As a warmup, we first consider the one-mode approximation $M=1$, so that the Green's function is $ G_1^{\mathrm{R}}(\omega) = r_1/(\omega - \omega_1)$.
This approximation requires that $\omega_1$ is purely imaginary so that $\omega_1 \equiv - \ii \Gamma_1$ ($\Gamma_1 > 0$). As such it can only work in the regime $\mu \geq 0.151$ which is beyond the first exceptional point. The calculation in this case is similar to that in Ref.~\cite{Nosaka:2020nuk}. It follows that $\pi_{Q}(\partial_t) = \partial_t^2 - a_1^2$ and $\pi_{P}(\partial_t) = r_1^2$. The OTOC equation \eqref{eq:f_diff_eq} reduces to
\begin{equation}
    \label{eq:OTOC_eq_one_mode}
    f''(t) + V_1 \e^{-(q-2) \Gamma_1 \abs{t}} f(t) = a_1^2 f(t) \, ,
\end{equation}
with
\begin{equation}
    a_1 \equiv \Gamma_1 + \frac{\lambda}{2} \, , 
    \quad
    V_1 \equiv \frac{(q-1)J^2 r_1^q}{2^{q-2}} \, .
\end{equation}
This equation can be recast into a Bessel equation 
\begin{equation}
    u^2 \dv[2]{f}{u} + u \dv{f}{u} + (u^2 - \nu^2) f = 0 \, ,
    \quad
    t > 0 \, ,
\end{equation}
with a transformation of variables
\begin{equation}
    \label{eq:one_QNM_u_nu_relations}
    u(t) \equiv u_0 \e^{- (q-2) \Gamma_1 \abs{t} / 2} \, , 
    \quad
    u_0  \equiv \frac{2 \sqrt{V_1}}{(q-2) \Gamma_1} \, ,
    \quad
    \nu \equiv \frac{2a_1}{(q-2) \Gamma_1} \, .
\end{equation}
The asymptotic behavior as $t \rightarrow \infty$ then selects the solution $f(u) = \mathcal{N} J_{\nu}(u)$, where $J_{\nu}(u)$ is the Bessel function of the first kind and $\mathcal{N}$ is a normalization factor.

\begin{figure}[!t]
\begin{center}
    \includegraphics[width=0.45\textwidth]{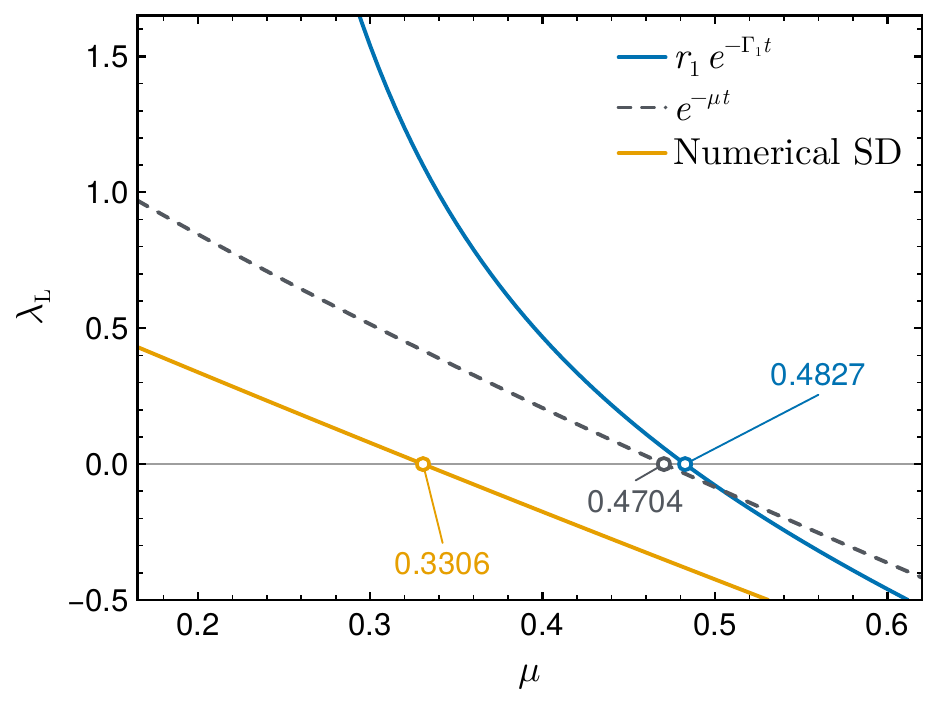}
    \caption{Lyapunov exponent obtained from the one-mode approximation. The blue curve uses the leading resonance data $(\omega_1, r_1)$ obtained from perturbation theory, and the gray dashed curve simply assumes $G^{\rm{R}}(t) = -\ii \theta(t) \e^{-\mu t}$ for reference.}
    \label{fig:lambda_one_QNM}
\end{center}
\end{figure}

Equivalently, we may also employ our ansatz to solve it. In the one-mode approximation there is exactly one vector $\vec{n}_d \equiv [(q-2)d+1]\vec{e}_1$ in each shell $\mathcal{S}_{d}$, so that $a_{\vec{n}_d} = a_1 + (q-2)d \, \Gamma_1$ and the formal solution reads $f(t) = \sum_{d=0}^{\infty} f_{\vec{n}_d} \e^{- a_{\vec{n}_d} \abs{t}}$. Substituting it into the OTOC equation~\eqref{eq:OTOC_eq_one_mode}, for $t>0$ we find the recursion relation 
\begin{equation}
    f_{\vec{n}_d} = - \frac{V_1/[(q-2)\Gamma_1]^2}{d(d+\nu)} f_{\vec{n}_{d-1}}= \dots 
    = \frac{\bigl[-V_1/((q-2)\Gamma_1)^2\bigr]^d}{d! (1+\nu)_d} f_{\vec{e}_1} \, ,
    \quad
    (d \geq 1) \, .
\end{equation}
The formal solution therefore exactly gives the series expansion of $J_{\nu}$,
\begin{equation}
    f(t) = f_{\vec{e}_1} \, \e^{-a_1 \abs{t}} \sum_{d=0}^{\infty} \frac{(-V_1 \e^{-(q-2) \Gamma_1 \abs{t}} /((q-2) \Gamma_1)^2)^d}{d! (1 + \nu)_d}
    = f_{\vec{e}_1} \Gamma(1+\nu) (u_0 / 2)^{-\nu}  J_{\nu}(u) \, .
\end{equation}
The condition at $t=0^+$ requires $f'(0^+) = 0$, so that
\begin{equation}
    \label{eq:Lyapunov_one_mode}
    J_{\nu}'(u_0) = 0 \, , 
    \quad
    \lambda_{\mathrm{L}} = [(q-2) \, \nu - 2] \Gamma_1 \, .
\end{equation}
Note that we are considering just the one-mode approximation, so that there are no derivatives of the Dirac delta function for $t=0^+$ according to \cref{eq:E_lk_elements}. The matrix $\mathcal{E}$ is just a $1 \times 1$ matrix. The numerical solutions of this equation produce the Lyapunov exponent which we show in \cref{fig:lambda_one_QNM} as the blue curve.

For vanishing Lyapunov exponent, the one-mode approximation result \eqref{eq:Lyapunov_one_mode} gives $\nu = 1$ for $q=4$ so that the condition reduces to $J'_{1}(u_0) = 0$, giving $u_0 \approx 1.841$. Using the definition of $u_0$ we just have
\begin{equation}
    \lambda_{\mathrm{L}} = 0 
    \quad \Rightarrow \quad 
    1.841 = \frac{\sqrt{3} J r_1^2}{2 \Gamma_1} \, .
\end{equation}
For $\mu \geq \mu_c$ with $\mu_c \approx 0.151$ the first exceptional point, we have the behaviors $r_1(\mu) = 0.438 + 0.433/\sqrt{\mu-\mu_c}$ and $\Gamma_1(\mu) = - \Im \omega_1(\mu) = 0.814 - 0.964\sqrt{\mu-\mu_c}+1.25(\mu-\mu_c)$ according to numerical fittings from~\cref{sec:resonance_results}. Substituting them into this equation yields the solution $\mu \approx 0.48$, at which the Lyapunov exponent vanishes. This is consistent with the blue curve in \cref{fig:lambda_one_QNM}.

Comparison with the numerical SD results (orange curve), however, shows that this coarse approximation of the Green's function is insufficient and overestimates the Lyapunov exponent. To give an accurate calculation we therefore need to include more resonances which we demonstrate below.

\subsection{Multi-mode calculation}

We now turn to the multi-mode calculation with $M \geq 2$. To illustrate the general construction, we first consider $M=2$ and $q=4$. Defining $\mathcal{N} \equiv r_1 + r_2$ and assuming $\mathcal{N} \neq 0$, we have
\begin{equation}
    G_2^{\mathrm{R}}(\omega) = \mathcal{N} \frac{\omega - \zeta_1}{(\omega - \omega_1)(\omega - \omega_2)} \, , 
    \qquad
    \zeta_1 \equiv \mathcal{N}^{-1} (r_1 \omega_2 + r_2 \omega_1) \, .
\end{equation}
It follows from \eqref{eq:pi_Q_def} and \eqref{eq:pi_P_def} that
\begin{equation} 
    \pi_Q(\partial_t) \equiv (\partial_t^2 - a_1^2)(\partial_t^2 - a_2^2) \, , 
    \quad
    \pi_P(\partial_t) \equiv \mathcal{N}^2 (\partial_t^2 - \hat{a}_1^2) \, ,
\end{equation}
where $a_k \equiv \ii \omega_k + \lambda/2$ and $\hat{a}_1 \equiv \ii \zeta_1 + \lambda/2$. The explicit form of the kernel equation \eqref{eq:f_diff_eq} then reads
\begin{equation} \label{eq:OTOC_eq_2modes}
    (\partial_t^2 - a_1^2)(\partial_t^2 - a_2^2) f(t) = \mathcal{N}^2 (\partial_t^2 - \hat{a}_1^2) [R(t) f(t)] \, .
\end{equation}
With the two-mode truncation the formal solution of $f(t)$ is expanded in the lattice $\cup_{d=0}^{\infty} \mathcal{S}_d$. The shell $\mathcal{S}_d$ consists of pairs $\vec{n} = (n_1, n_2) \in \mathbb{N}^2$ with $n_1 + n_2 = 2d + 1$ and $n_1, n_2$ nonnegative integers. Let us also define $\vec{\omega} \equiv (\omega_1, \omega_2)$ so that $\vec{n} \cdot \vec{\omega} = n_1 \omega_1 + n_2 \omega_2$. The rung factor $R(t)$ is thus given by
\begin{equation}
    R(t) = - \frac{3 J^2}{4} \Biggl(
        \sum_{k=1}^{2} r_k \e^{-\ii \omega_k \abs{t}}
    \Biggr)^2
    = 
    R_{2\vec{e}_1} \e^{-\ii 2\vec{e}_1 \cdot \vec{\omega} \abs{t}}
    + R_{\vec{e}_1 + \vec{e}_2} \e^{-\ii (\vec{e}_1 + \vec{e}_2) \cdot \vec{\omega} \abs{t}}
    + R_{2\vec{e}_2} \e^{-\ii 2\vec{e}_2 \cdot \vec{\omega} \abs{t}} \, ,
\end{equation}
where
\begin{equation}
    R_{2\vec{e}_1} \equiv R_0 r_1^2 \, , \quad
    R_{\vec{e}_1 + \vec{e}_2} \equiv 2 R_0 r_1 r_2 \, , \quad
    R_{2\vec{e}_2} \equiv R_0 r_2^2 \, , 
    \quad
    R_0 \equiv - \frac{3J^2}{4} \, .
\end{equation}
As illustrated in \cref{fig:lattice_two_QNMs}, each rung factor then adds two resonances, where the three possible increments are $2\vec{e}_1$, $\vec{e}_1 + \vec{e}_2$ and $2\vec{e}_2$.

The formal solution of $f(t)$ \eqref{eq:f_ansatz} in this case is expanded as
\begin{equation} \label{eq:f_ansatz_2modes}
    f(t) = \sum_{k=1}^{2} f_{\vec{e}_k} \sum_{d=0}^{\infty} \sum_{\vec{n} \in \mathcal{S}_d} T_{\vec{n},\vec{e}_k} \e^{- a_{\vec{n}} \abs{t}} \, , 
    \quad
    a_{\vec{n}} \equiv \frac{\lambda}{2} + \ii (n_1 \omega_1 + n_2 \omega_2) \, .
\end{equation}
Here, we used the linearity relation $f_{\vec{n}} = \sum_{k=1}^{2} T_{\vec{n},\vec{e}_k} f_{\vec{e}_k}$. By definition, the transfer coefficients at depth $0$ give the initial condition with $T_{\vec{e}_j, \vec{e}_k} = \delta_{j,k}$ and $1 \leq j, k \leq 2$. To solve for the Lyapunov exponent we need to consider the $t>0$ and $t=0^+$ behavior of $f(t)$ with substitution into the kernel equation \eqref{eq:OTOC_eq_2modes}. The former gives the recursion relation of the transfer coefficients $T_{\vec{n},\vec{e}_k}$, while the latter gives rise to an equation that determines the Lyapunov exponent.

Let us first consider the case $t>0$. Substituting this formal solution into the kernel equation \eqref{eq:OTOC_eq_2modes} gives
\begin{equation}
    \sum_{k=1}^{2} f_{\vec{e}_k} \sum_{d=1}^{\infty} \sum_{\vec{n} \in \mathcal{S}_d} \left[
        \pi_{Q}(a_{\vec{n}}) T_{\vec{n},\vec{e}_k} 
        - \pi_{P}(a_{\vec{n}}) \sum_{\vec{m} \in \{2\vec{e}_1, \vec{e}_1 + \vec{e}_2, 2\vec{e}_2\}} R_{\vec{m}} T_{\vec{n} - \vec{m}, \vec{e}_k}
    \right] \e^{-a_{\vec{n}} t}
    = 0 \, ,
    \quad 
    (t > 0) \, .
\end{equation}
Note that the formal solution automatically satisfies the kernel equation for the shallowest depth $d=0$. It therefore determines the recursion relation for $d \geq 1$
\begin{equation}
    T_{\vec{n},\vec{e}_k} = - \frac{3 J^2}{4} \frac{\mathcal{N}^2 (a_{\vec{n}}^2- \hat{a}_1^2)}{(a_{\vec{n}}^2 - a_1^2)(a_{\vec{n}}^2 - a_2^2)} \Bigl(
        r_1^2 T_{\vec{n} - 2 \vec{e}_1, \vec{e}_k}
        + 2 r_1 r_2 T_{\vec{n}-\vec{e}_1 - \vec{e}_2, \vec{e}_k}
        + r_2^2 T_{\vec{n} - 2 \vec{e}_2, \vec{e}_k}
    \Bigr) \, , 
    \quad
    \abs{\vec{n}} > 1 \, .
\end{equation}

Next, we substitute the formal solution \eqref{eq:f_ansatz_2modes} into the kernel equation \eqref{eq:OTOC_eq_2modes} at $t=0^+$. Using \cref{eq:f_abs_t_derivative}, we find that for this two-mode approximation, the coefficients of $\delta(t)$ and $\delta^{(2)}(t)$ must vanish, which respectively give
\begin{equation}
    f'''(0^+) - (a_1^2 + a_2^2) f'(0^+) - \mathcal{N}^2 (R f)'(0^+) = 0 \, , 
    \quad
    \text{and}
    \quad
    f'(0^+) = 0 \, .
\end{equation}
They simplify to
\begin{equation} \label{eq:f_t0plus_condition_2modes}
    f'''(0^+) - \mathcal{N}^2 R'(0^+) f(0^+) = 0 \, ,
    \quad
    \text{and}
    \quad
    f'(0^+) = 0 \, , 
\end{equation}
with $R'(0^+)$ given by
\begin{equation}
    R'(0^+) = \frac{\ii 3J^2}{2} \mathcal{N} (r_1 \omega_1 + r_2 \omega_2) \, .
\end{equation}
Plugging the formal solution into the conditions \eqref{eq:f_t0plus_condition_2modes}, we find that
\begin{align}
    \sum_{k=1}^{2} f_{\vec{e}_k} \sum_{d=0}^{\infty} \sum_{\vec{n} \in \mathcal{S}_d} \bigl(a_{\vec{n}}^3 + \mathcal{N}^2 R'(0^+)\bigr) T_{\vec{n}, \vec{e}_k} & = 0 \, , \\ 
    \sum_{k=1}^{2} f_{\vec{e}_k} \sum_{d=0}^{\infty} \sum_{\vec{n} \in \mathcal{S}_d} T_{\vec{n}, \vec{e}_k} a_{\vec{n}} & = 0 \, .
\end{align}
These are linear equations for the $f_{\vec{e}_k}$, i.e., the relative-time OTOC mode at its shallowest depth. They can be compactly written as 
\begin{equation}
    \sum_{k=1}^{2} \mathcal{E}_{\ell k} f_{\vec{e}_k} = 0 \, ,
\end{equation}
with the $2 \times 2$ matrix
\begin{equation}
    \mathcal{E} \equiv 
    \sum_{d=0}^{\infty} \sum_{\vec{n} \in \mathcal{S}_d}\begin{pmatrix}
        \bigl(a_{\vec{n}}^3 + \mathcal{N}^2 R'(0^+) \bigr) T_{\vec{n},\vec{e}_1} &
        \bigl(a_{\vec{n}}^3 + \mathcal{N}^2 R'(0^+) \bigr) T_{\vec{n},\vec{e}_2} \\
        a_{\vec{n}} T_{\vec{n},\vec{e}_1} &
        a_{\vec{n}} T_{\vec{n},\vec{e}_2}
    \end{pmatrix} \, .
\end{equation}
The Lyapunov exponent is determined by the largest real root of $\det \mathcal{E} = 0$. In practice, we truncate the sum at a finite depth and check the convergence against the truncation depth.

\begin{figure}[!t]
\begin{center}
    \includegraphics[width=0.5\textwidth]{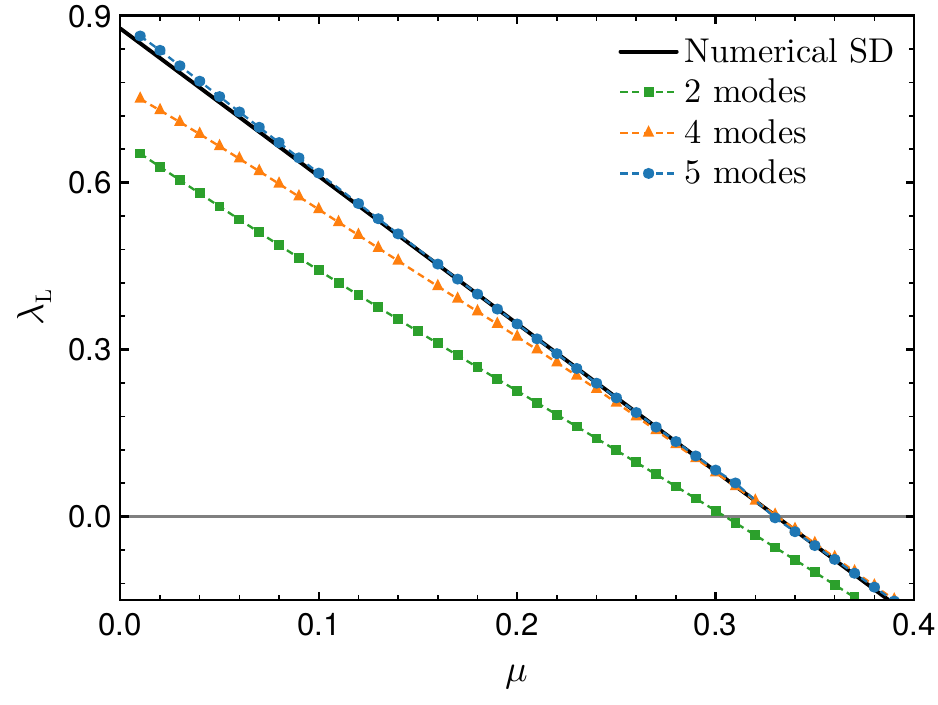}
    \caption{Lyapunov exponent computed from the condition $\det(\mathcal{E}) = 0$, with a depth truncation at $d_{\max} = 7$. The black solid line shows $0.8768-2.6521\mu$ obtained from a linear fit to the numerical solutions of SD equations~\cite{Garcia-Garcia:2024tbd}.
    }
    \label{fig:Lyapunov_QNM}
\end{center}
\end{figure}

The calculation for $M > 2$ proceeds similarly, with the matching matrix $\mathcal{E}$ constructed explicitly using \cref{eq:E_lk_elements}. In \cref{fig:Lyapunov_QNM}, we present the Lyapunov exponent obtained by solving $\det \mathcal{E}(\lambda_{\mathrm{L}}) = 0$ for different truncations of the
QNM expansion. The two-mode approximation already substantially improves upon the one-mode result, although it tends to underestimate the Lyapunov exponent. The agreement improves as more resonances are included, and the five-mode approximation accurately reproduces the numerical results of Ref.~\cite{Garcia-Garcia:2024tbd}.

\begin{figure}[!t]
\begin{center}
    \begin{subfigure}[b]{0.48\textwidth}
        \includegraphics[width=\textwidth]{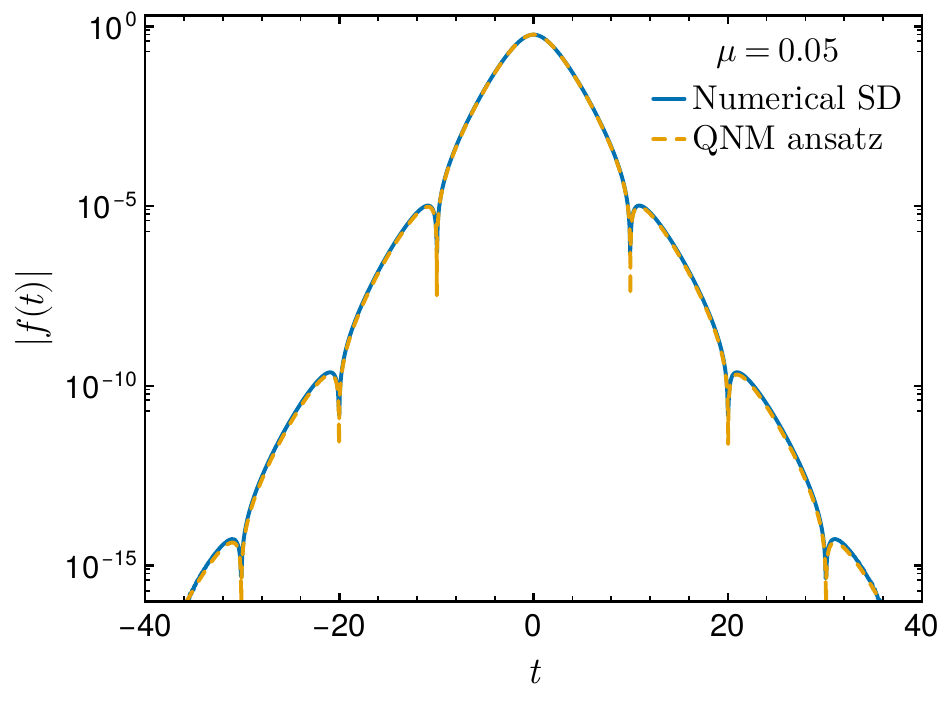}
        \subcaption{$\mu=0.05$}
    \end{subfigure}
    \hfill
    \begin{subfigure}[b]{0.48\textwidth}
        \includegraphics[width=\textwidth]{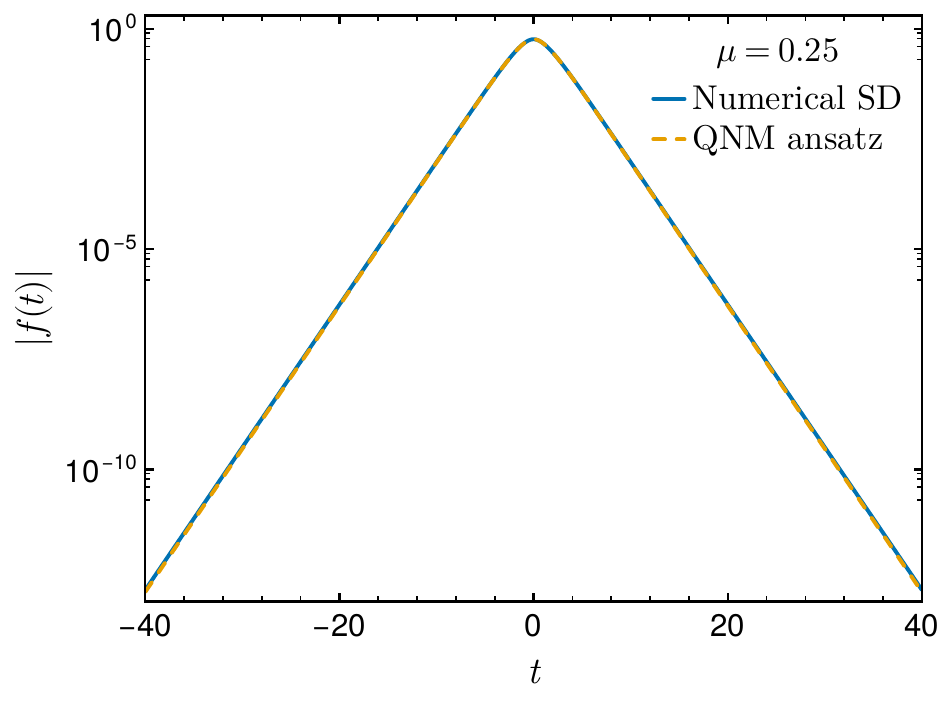}
        \subcaption{$\mu=0.25$}
    \end{subfigure}
    \caption{Comparison of numerical solutions with the resonance ansatz~\eqref{eq:f_ansatz} for the normalized magnitudes of the OTOC relative-time mode $f(t)$ in the time domain with a five-mode approximation. In both cases we perform the normalization $\int_{\mathbb{R}} |f(t)|^2 \dd{t} = 1$.}
    \label{fig:OTOC_relative_time_mode_comparison}
\end{center}
\end{figure}

A more stringent test of the QNM expansion is provided by the relative-time mode $f(t)$ of the OTOC. In \cref{fig:OTOC_relative_time_mode_comparison}, we compare $f(t)$ obtained by directly solving the eigenvalue equation for the OTOC kernel with that obtained from the five-mode approximation to the ansatz~\eqref{eq:f_ansatz}. We find excellent agreement over the entire time interval shown.

\section{Conclusions}
\label{sec:conclusions}

In this work we study the quasi-normal modes and their relation to quantum chaos in the Lindblad SYK model with linear jump operators.
Using high-precision arithmetic, we uncover a rich structure of the QNM spectrum
that is difficult to resolve by direct fits to the numerical solutions of the SD equations.
For example, the two leading modes coalesce at a second-order EP around
$\mu = 0.151$, while the third and fourth modes exhibit another EP around
$\mu = 0.309$. The fifth, sixth, and seventh modes exhibit a more intricate structure, with three successive pole collisions in the narrow dissipation regime $0.3 < \mu < 0.326$.
More interestingly, the QNMs (at least the first seven) show no EPs and vary smoothly with the dissipation strength~$\mu$ beyond the point at which the Lyapunov exponent vanishes (at $\mu \gtrsim 0.3306$)
and the system is no longer quantum chaotic.
As the dissipation strength $\mu$ further increases, all subleading resonances are progressively suppressed through pole--zero cancellations except for the leading mode, as we demonstrated analytically in the large-$\mu$ expansion.

The $\mu$-dependent part of the Liouvillian is a two-body interaction, and therefore integrable. The vanishing of the Lyapunov exponent is  thus consistent with a chaotic--integrable transition~\cite{Garcia-Garcia:2017bkg}, which has been observed for the Maldacena--Qi model \cite{Maldacena:2018lmt,Garcia-Garcia:2019poj} that is closely related to the vectorized form of the Lindbladian discussed in this paper.

To study the relation between the QNMs and quantum chaos, we have considered the resonance expansion of the Green's function in connection with the connected OTOC. 
We show that an accurate description of the Green's function is obtained by just including the five lowest resonances---two resonances are not sufficient. 
To recover the correct value of the Lyapunov exponent also requires at least five resonances.
This suggests that scrambling involves a collective contribution of the QNMs, although the late-time relaxation of the Green's function is dominated by the leading single mode.
This is consistent with the picture that scrambling happens at intermediate times, well before the timescale where the Green's function is dominated by a single mode \cite{Garcia-Garcia:2026nlo}.
 
The primary method to obtain the QNMs and their amplitudes is a sufficiently high-order Pad\'{e} approximant of the Green's function in the frequency domain, whose poles give rise to the quasi-normal frequencies, and the residues at these poles determine their amplitudes. A complementary approach is to solve a generalized eigenvalue problem directly in the time domain following Dodelson's work~\cite{Dodelson:2024atp}. Both methods require the Taylor expansion of the Green's function about $t=0^+$ as an input, which is generated from the SD equation and shows a finite radius of convergence. This naturally raises the question of whether the quasi-normal modes can be obtained without a perturbative expansion. Borrowing the ideas from various bootstrap methodologies, one may develop a quasi-normal mode bootstrap through the  explicit use of the SD equations, positivity, and complex analysis techniques \cite{Cho:2024kxn,Cho:2025vws,Dodelson:2026hjm}. Such a framework could give rigorous bounds on the quasi-normal modes as well as the exceptional points.
A successful implementation might further clarify the analytic properties of the Green's function, instead of the simple meromorphic assumptions of these two methods. Another interesting question is whether there exist instanton-like contributions beyond all orders in the Taylor expansion of the Green's function. We leave these interesting questions for future work.

\acknowledgments{
    X.L. and J.Z. are partially supported by the National Natural Science Foundation of China (NSFC), Individual Grant No. 12374138. J.J.M.V. is supported by US DOE Grant No. DE-FG02-88ER40388, and acknowledges hospitality and support for visits from Shanghai Jiao Tong University.
}

\appendix

\section{Dodelson's method}
\label{app:dod}

We consider a resonance expansion of a perturbative series
\be
C(t) = \sum_{n=0}^{S-1} r_n \e^{-\ii \omega_n t} \, , \quad t > 0 \, .
\ee
A linear problem to determine $r_n$ and $\omega_n$ for $n=0, 1, \dots, S-1$
is obtained by evaluating~\cite{Hua:1990ieee,Dodelson:2024atp}
\be
C(j\Delta t) \, , \quad j =0, 1, \dots, 2S -1 \, ,
\ee
and considering the eigenvalue problem
\be
\det[M_{jk}]_{0 \le j,k \le S-1} = 0 \, ,
\label{cmatrix}
\ee
with
\be
M_{jk}=  C((j+k+1)\Delta t) - \lambda C((j+k)\Delta t).
\ee
Then, for $\lambda = \exp(-\ii\omega_p \Delta t) $
\be
M_{jk} &=& \sum_n r_n e^{-\ii \omega_n(j+k)\Delta t} ( e^{-\ii\omega_n \Delta t} -  e^{-\ii\omega_p \Delta t})\nn\\
&=&\sum_{n\ne p}  r_n e^{-\ii \omega_n(j+k)\Delta t} ( e^{-\ii\omega_n \Delta t} -  e^{-\ii\omega_p \Delta t}) \, .
\ee
Now we consider
\be
\sum_j a_j M_{jk}
\ee
with $a_j$ defined by
\be
\prod_{n\ne p} (z -e^{-\ii \omega_n \Delta t} ) =\sum_{j=0}^{S-1} a_j z^j \, .
\ee
Then
\be
\sum_j a_j M_{jk} =\sum_{n\ne p}  r_n  \sum _j a_j e^{-\ii \omega_n j \Delta t} e^{-\ii \omega_n k\Delta t}( e^{-\ii\omega_n \Delta t}  -  e^{-\ii\omega_p \Delta t}) \, .
\ee
The sum over $j$ vanishes for all $\omega_n \ne \omega_p$. We conclude that for
$\lambda = \exp(-\ii \omega_p \Delta t)$ there is a linear relation between the rows of
the matrix $M$. Therefore, the eigenvalues can be obtained from the generalized eigenvalue equation
\be
\det M = 0 \, .
\ee

\section{Vandermonde method to evaluate the amplitudes}
\label{app:Vandermonde}

We apply the Pad\'e approximant to
\be
P_d(\omega) &=&  \sum_{k=0}^n \frac {c_k}{\omega^{k+1}}=
  \sum_{k=1}^\infty \frac{r_k}{\omega-\omega_k}
  \nn\\ &=& \sum_{k=1}^n \sum_{p=1}^\infty r_k \frac {\omega_k^{p-1}}{\omega^{p}} \, .
\ee
If we define the matrix
\be
V_{pk} \equiv \omega_k^{p-1} \, ,
\ee
then the amplitudes are given by
\be
r_k = \sum_{p=1}^{n} (V^{-1})_{kp} c_{p-1} \, .
\label{vdm}
\ee

Since the Pad\'e approximant can be written as
\be
P_d(\omega) = \frac {P_{n-1}(\omega)}{\prod_{k=1}^n (\omega - \omega_k) } \, ,
\ee
the coefficients $r_k$ can also be obtained from the residues
\be
r_k =\lim_{\omega\to \omega_k} (\omega -\omega_k) P_d(\omega) \, .
\ee
The two methods give the same result. 

\section{Exceptional points of a \texorpdfstring{$2 \times 2$}{2 by 2} matrix}
\label{app:excp}

We consider the exceptional points of the Green's function of the $2\times 2$ matrix
\be
H=\bmat
a+ \ii \sqrt{ \mu} & \sqrt {\mu_c}\\
  \sqrt{\mu_c} &a - \ii  \sqrt {\mu}
  \emat \, .
\ee
The Green's function is given by
\be
  G(\omega) = \frac 1{\omega -H} \, .
\ee
The two resonance frequencies are equal to
\be
\omega_1 =a - \sqrt{\mu_c-\mu} \, , \qquad \omega_2 =a + \sqrt{\mu_c-\mu} \, .
\ee
We can rewrite $G_{11}(\omega)$ in terms of a resonance expansion as
\be
G_{11}(\omega)=\frac{r_1}{\omega-\omega_1} +\frac{r_2}{\omega-\omega_2} 
\ee
with
\begin{align}
r_1 & = \frac 12 - \ii \frac{\sqrt{\mu}}{2\sqrt{\mu_c-\mu}} \, ,\\ 
r_2 & = \frac 12 + \ii \frac{\sqrt{\mu}}{2\sqrt{\mu_c-\mu}} \, . 
\end{align}
This is exactly the behavior we have found for the dissipative SYK model.

\section{Explicit expressions for the large-\texorpdfstring{$\mu$}{mu} expansion}
\label{app:explit}

In this section, we give explicit expressions for the perturbative coefficients, the resonances and their amplitudes obtained from the large-$\mu$ expansion at $q=4$.

Using the notation that $x \equiv \mu t$, we consider the expansion
\be
G^{\rm{R}}(x/\mu) = -\ii\theta(x) \e^{-x} \sum_{n=0}^\infty \varepsilon^n \mathsf{c}_n(x)
\ee
with
\be
\varepsilon = \frac{J^2}{4\mu^2} \, .
\ee
The large-$\mu$ expansion of the first five perturbative coefficients is given by
\begin{align}
    \mathsf{c}_1(x) & = \left(\frac{1}{4} -\frac{x}{2}\right)-\frac{\e^{-2 x}}{4}\, , \\
    \mathsf{c}_2(x) & = \left(-\frac{3}{64} -\frac{x}{16} + \frac{x^2}{8} \right) + \frac{1}{4} \e^{-2 x} x +\frac{3 \e^{-4x}}{64} \, , \\
    \mathsf{c}_3(x) & = \left(\frac{19}{768}+\frac{x}{64}-\frac{x^3}{48}\right)
    +\e^{-2 x} \left(-\frac{x^2}{8}-
    \frac{5x}{64}+\frac{5}{256}\right)
    +\e^{-4 x}\left(-\frac{3 x}{32}-\frac{9}{256}\right) 
    -\frac{7 \e^{-6 x}}{768}\, , \\
   \mathsf{c}_4(x) & = \left(-\frac{1937}{147456}-\frac{21 x}{2048}+\frac{x^3}{384}+\frac{x^4}{384}\right)
   +\e^{-2 x} \left(\frac{x^3}{24}+\frac{5
   x^2}{64}+\frac{3 x}{256}-\frac{1}{64}\right) \nonumber \\
   & \quad 
    +\e^{-4 x} \left(\frac{3 x^2}{32}+\frac{21
   x}{256}+\frac{75}{4096}\right)
   +\e^{-6 x} \left(\frac{19x}{768}+\frac{5}{576}\right) 
   +\frac{29 \e^{-8x}}{16384} \, , \\
   \mathsf{c}_5(x) & = 
   \left(\frac{228109}{29491200} 
   +\frac{2267 x}{368640}
   +\frac{13 x^2}{12288}
   -\frac{x^3}{1024}
   -\frac{x^4}{1536}
   - \frac{x^5}{3840}
   \right) \nonumber \\
   & \quad
   + \e^{-2 x} \left(-\frac{x^4}{96}-\frac{5 x^3}{128}-\frac{69 x^2}{2048}+\frac{65
   x}{8192}+\frac{507}{65536}\right)
    + \e^{-4 x} \left(-\frac{x^3}{16}-\frac{3 x^2}{32}-\frac{429
   x}{8192}-\frac{79}{16384}\right) 
    \nonumber \\
   & \quad
    + \e^{-6 x} \left(-\frac{13 x^2}{384}-\frac{541
   x}{18432}-\frac{293}{36864}\right) 
   + \e^{-8 x} \left(-\frac{101
   x}{16384}-\frac{309}{131072}\right)
   -\frac{563 \e^{-10 x}}{1638400} \, . 
\end{align}
The lowest four intermediate functions $\mathsf{F}_k(x,\varepsilon)$ are given by
\be
    \mathsf{F}_{0}(x, \varepsilon) &=& 
    1
    +\varepsilon \left(\frac{1}{4}-\frac{x}{2}\right)
    +\varepsilon^2 \left(\frac{x^2}{8}-\frac{x}{16}-\frac{3}{64}\right)
    + \varepsilon^3 \left(-\frac{x^3}{48}+\frac{x}{64}+\frac{19}{768}\right)
       \hspace*{-2cm}\nn\\
    &&
    +\varepsilon^4 \left(\frac{x^4}{384}+\frac{x^3}{384}-\frac{21
   x}{2048}-\frac{1937}{147456}\right)
    \nonumber \\
    &&
   +\varepsilon^5 \left(-\frac{x^5}{3840}-\frac{x^4}{1536}-\frac{x^3}{1024}+\frac{13
   x^2}{12288}+\frac{2267 x}{368640}+\frac{228109}{29491200}\right)
       \nonumber \\
    &&
   +\varepsilon^6 \left(\frac{x^6}{46080}+\frac{x^5}{10240}+\frac{7 x^4}{24576}+\frac{41
   x^3}{147456}-\frac{1837 x^2}{1966080}-\frac{1384037
   x}{353894400}-\frac{203070413}{42467328000}\right) 
\nn \\ &&
   + O(\varepsilon^7) \, ,
   \\[12pt]
   \mathsf{F}_{1}(x, \varepsilon) &=  &\,
   -\frac{\varepsilon }{4}
   +\frac{\varepsilon ^2 x}{4}
   +\varepsilon ^3 \left(-\frac{x^2}{8}-\frac{5
   x}{64}+\frac{5}{256}\right)+\varepsilon ^4 \left(\frac{x^3}{24}+\frac{5
   x^2}{64}+\frac{3 x}{256}-\frac{1}{64}\right)
   \nonumber \\
   && +\varepsilon ^5
   \left(-\frac{x^4}{96}-\frac{5 x^3}{128}-\frac{69 x^2}{2048}+\frac{65
   x}{8192}+\frac{507}{65536}\right)
   \nonumber \\
   && +\varepsilon ^6 \left(\frac{x^5}{480}+\frac{5
   x^4}{384}+\frac{151 x^3}{6144}+\frac{79 x^2}{8192}-\frac{4157
   x}{491520}-\frac{55747}{19660800}\right)
   + O(\varepsilon^7) \, ,
   \\[12pt]
   \mathsf{F}_{2}(x, \varepsilon) &= &\,
   \frac{3 \varepsilon ^2}{64}
   +\varepsilon^3 \left(-\frac{3 x}{32}-\frac{9}{256}\right)
   +\varepsilon ^4 \left(\frac{3 x^2}{32}+\frac{21
     x}{256}+\frac{75}{4096}\right)
   \nn\\ &&+\varepsilon ^5 \left(-\frac{x^3}{16}-\frac{3
   x^2}{32}-\frac{429 x}{8192}-\frac{79}{16384}\right)
    +\varepsilon ^6
   \left(\frac{x^4}{32}+\frac{9 x^3}{128}+\frac{285 x^2}{4096}+\frac{3057
   x}{131072}-\frac{4729}{3145728}\right)
   \nonumber \\
   && +\varepsilon ^7
   \left(-\frac{x^5}{80}-\frac{5 x^4}{128}-\frac{241 x^3}{4096}-\frac{2611
   x^2}{65536}-\frac{9913 x}{1572864}+\frac{14111}{4194304}\right)
   + O(\varepsilon^8) \, ,
   \\[12pt]
   \mathsf{F}_{3}(x, \varepsilon) &=  &\,
   -\frac{7 \varepsilon ^3}{768}
   +\varepsilon ^4 \left(\frac{19 x}{768}+\frac{5}{576}\right) 
   +\varepsilon ^5 \left(-\frac{13 x^2}{384}-\frac{541
   x}{18432}-\frac{293}{36864}\right)
   \nonumber \\
   && +\varepsilon ^6 \left(\frac{287
   x^3}{9216}+\frac{439 x^2}{9216}+\frac{1403
   x}{49152}+\frac{16235}{2654208}\right)
   \nonumber \\
   && +\varepsilon ^7 \left(-\frac{1597
   x^4}{73728}-\frac{11117 x^3}{221184}-\frac{1841 x^2}{36864}-\frac{1003727
   x}{42467328}-\frac{4442495}{1019215872}\right)
   \nonumber \\
   && +\varepsilon ^8 \left(\frac{8957
   x^5}{737280}+\frac{17317 x^4}{442368}+\frac{25177 x^3}{442368}+\frac{1878019
   x^2}{42467328}+\frac{45532523
     x}{2548039680}+\frac{93754411}{33973862400}\right)
   \nn\\
   &&+ O(\varepsilon^9) \, .
   \label{eq:large_mu_F3_expansion}
\ee
Explicitly, the low-lying QNMs are found to be
\begin{align}
    \label{eq:large_mu_omega_0_in_varepsilon}
    \frac{\ii}{\mu} \omega_1(\varepsilon) & = 
    1 
    + \frac{\varepsilon}{2} 
    - \frac{\varepsilon^2}{16} 
    + \frac{3 \varepsilon^3}{128}
    - \frac{67 \varepsilon^4}{6144} 
    + \frac{8537 \varepsilon^5}{1474560} 
    - \frac{1173487 \varepsilon^6}{353894400} 
    + \frac{237680839 \varepsilon^7}{118908518400}
    \nonumber \\
    & \quad 
    - \frac{1248335746669 \varepsilon^8}{998831554560000} 
    + \frac{336958828666049 \varepsilon^9}{419509252915200000} 
    - \frac{424790094741739427 \varepsilon^{10}}{805457765597184000000}
    + O(\varepsilon^{11}) \, , \\[12pt]
    \label{eq:large_mu_omega_1_in_varepsilon}
    \frac{\ii}{\mu} \omega_2(\varepsilon) & = 
    3 
    + \varepsilon 
    - \frac{5 \varepsilon^2}{16} 
    + \frac{\varepsilon^3}{8} 
    - \frac{113 \varepsilon^4}{2048}
    + \frac{6491 \varepsilon^5}{245760} 
    - \frac{17251 \varepsilon^6}{1228800} 
    + \frac{820820801 \varepsilon^7}{99090432000} 
    \nonumber \\
    & \quad
    - \frac{5213694169 \varepsilon^8}{990904320000}
    + \frac{970317398586149 \varepsilon^9}{279672835276800000} 
    - \frac{353340730679899 \varepsilon^{10}}{152202903552000000}
    + O(\varepsilon^{11}) 
    \, , \\[12pt]
    \frac{\ii}{\mu} \omega_3(\varepsilon) & = 
    5 
    + 2 \varepsilon 
    - \frac{\varepsilon^2}{4} 
    + \frac{19 \varepsilon^3}{128} 
    - \frac{509 \varepsilon^4}{6144} 
    + \frac{1945 \varepsilon^5}{36864} 
    - \frac{2823203 \varepsilon^6}{88473600} 
    + \frac{718365481 \varepsilon^7}{37158912000} 
    \nonumber \\
    & \quad
    - \frac{1151770602827 \varepsilon^8}{99883155456000} 
    + \frac{5829520467600923 \varepsilon^9}{839018505830400000} 
    - \frac{244670295998173733 \varepsilon^{10}}{57532697542656000000}
    + O(\varepsilon^{11}) \, .
\end{align}
The first three residues are given by
\begin{align}
    r_1(\varepsilon) & =
    1
    +\frac{\varepsilon }{4}
    -\frac{3 \varepsilon^2}{64}
    +\frac{19\varepsilon^3}{768}
    -\frac{1937 \varepsilon^4}{147456}
    +\frac{228109 \varepsilon^5}{29491200}
    -\frac{203070413 \varepsilon^6}{42467328000}
    +\frac{9567293579 \varepsilon^7}{3121348608000} \nonumber \\
    & \quad
    -\frac{11750559755341 \varepsilon^8}{5826517401600000}
    +\frac{381642841076346683\varepsilon^9}{281910217959014400000}
    -\frac{1249263116264402720491\varepsilon^{10}}{1353169046203269120000000}
\nn \\
    &\quad+ O(\varepsilon^{11}) \, , \\[12pt]
    r_2(\varepsilon) & 
    =
    -\frac{\varepsilon}{4} 
    +\frac{5 \varepsilon^3}{256}
    -\frac{\varepsilon^4}{64}
    +\frac{507 \varepsilon^5}{65536}
    -\frac{55747\varepsilon^6}{19660800}
    +\frac{857391 \varepsilon^7}{1048576000} 
    -\frac{3122407501 \varepsilon^8}{10404495360000}
    \nonumber \\
    & \quad
    +\frac{14523353879869 \varepsilon^9}{53271016243200000}
    -\frac{277347896707927 \varepsilon^{10}}{939700726530048000}
   + O(\varepsilon^{11}) \, , \\[12pt]
    r_3(\varepsilon) & 
    = 
    \frac{3 \varepsilon^2}{64}
    -\frac{9 \varepsilon^3}{256}
    +\frac{75 \varepsilon^4}{4096}
    -\frac{79 \varepsilon^5}{16384}
    -\frac{4729 \varepsilon^6}{3145728}
    +\frac{14111 \varepsilon^7}{4194304}
    -\frac{171381433 \varepsilon^8}{56623104000} \nonumber \\
    & \quad
    +\frac{1403926576147 \varepsilon^9}{665887703040000}
    -\frac{1509175470017069 \varepsilon^{10}}{1193270763847680000}
    + O(\varepsilon^{11}) \, .
\end{align}

In the last part of this appendix, we show the calculation of the corrections to the degenerate large-$\mu$ expansion of the resonances. To compute the corrections to the resonances, we write the expansion of $\mathsf{F}_{m}$ as
\begin{equation}
    \mathsf{F}_{m} = \sum_{n \geq m} \varepsilon^n \mathsf{P}_{n,m}(x) = \sum_{k=1}^{d} r_{m+1,k}(\varepsilon) \e^{-x \delta_{m+1,k}(\varepsilon)} \, , 
    \quad 
    m \geq 3 \, ,
\end{equation}
where $d$ denotes the number of split branches at level $m+1$. To compute the large-$\mu$ expansion of $\delta_{m+1,k}(\varepsilon)$, we consider a polynomial
\begin{equation} \label{eq:large_mu_R_polynomial}
    \mathsf{R}_{m, d}(z, \varepsilon) \equiv \prod_{k=1}^{d} \bigl(
        z - \delta_{m+1,k}(\varepsilon) 
    \bigr)
    = z^d + \mathsf{s}^{(m)}_{d-1}(\varepsilon) z^{d-1} 
        + \mathsf{s}^{(m)}_{d-2}(\varepsilon) z^{d-2}
        + \dots + \mathsf{s}^{(m)}_{0}(\varepsilon) \, . 
\end{equation}
The splittings $\delta_{m+1,k}$ are therefore the roots of the polynomial $\mathsf{R}_{m,d}$. To solve for $\delta_{m+1,k}$ we need to first solve for the coefficients $\mathsf{s}^{(m)}_{k}$ ($k=0,1,\dots, d-1$). This can be done if we consider the moments
\begin{equation}
    \mathsf{M}_{k}^{(m)} \equiv 
    (-1)^k \left. \partial_{x}^{k} \mathsf{F}_{m}(x, \varepsilon) \right|_{x=0} \, .
\end{equation}
On the one hand, using the expansion $\mathsf{F}_m = \sum_{n \geq m} \varepsilon^n \mathsf{P}_{n,m}(x)$ we can directly find the series expansion of the moments $\mathsf{M}^{(m)}_k$ in terms of $\varepsilon$. On the other hand, using the expansion $\mathsf{F}_{m} = \sum_{k=1}^{d} r_{m+1,k} \e^{-x \delta_{m+1, k}}$, we have the relation
\begin{equation}
    \mathsf{M}^{(m)}_{k} = \sum_{\ell=1}^{d} r_{m+1,\ell} [\delta_{m+1,\ell}]^{k} \, .
\end{equation}
Substituting this relation into the polynomial \eqref{eq:large_mu_R_polynomial} we have a system of linear equations for $\mathsf{s}^{(m)}_{k}$,
\begin{equation}
    \mathsf M^{(m)}_{k+d}+\sum_{j=0}^{d-1}\mathsf s_j^{(m)}\mathsf M^{(m)}_{k+j} = 0 \, ,
    \quad
    k = 0, 1, 2, \dots 
\end{equation}
Introducing the Hankel matrix
\begin{equation}
    \label{eq:large_mu_moment_Hankel}
    \mathsf H^{(m,d)}=\left(\mathsf M^{(m)}_{i+j-2}\right)_{1\leq i,j\leq d}
    = \begin{pmatrix}
        \mathsf{M}^{(m)}_{0} & \mathsf{M}^{(m)}_{1} & \mathsf{M}^{(m)}_{2} & \cdots & \mathsf{M}^{(m)}_{d-1} \\
        \mathsf{M}^{(m)}_{1} & \mathsf{M}^{(m)}_{2} & \mathsf{M}^{(m)}_{3} & \cdots & \mathsf{M}^{(m)}_{d} \\
        \mathsf{M}^{(m)}_{2} & \mathsf{M}^{(m)}_{3} & \mathsf{M}^{(m)}_{4} & \cdots & \mathsf{M}^{(m)}_{d+1} \\
        \vdots & \vdots & \vdots & \ddots & \vdots \\
        \mathsf{M}^{(m)}_{d-1} & \mathsf{M}^{(m)}_{d} & \mathsf{M}^{(m)}_{d+1} & \cdots & \mathsf{M}^{(m)}_{2d-2} \\
    \end{pmatrix} \, ,
\end{equation}
and also the vectors
\begin{equation}
    \vec{\mathsf{M}}^{(m)} \equiv - \begin{pmatrix}
        \mathsf{M}^{(m)}_{d} \\
        \mathsf{M}^{(m)}_{d+1} \\
        \vdots \\
        \mathsf{M}^{(m)}_{2d-1} \\
    \end{pmatrix}
    \, ,
    \quad
    \vec{\mathsf{s}}\,{}^{(m)} \equiv \begin{pmatrix}
        \mathsf{s}^{(m)}_0 \\
        \mathsf{s}^{(m)}_1 \\
        \vdots \\
        \mathsf{s}^{(m)}_{d-1} \\
    \end{pmatrix}
    \, .
\end{equation}
The coefficients are solved by
\begin{equation}
    \vec{\mathsf{s}}\,{}^{(m)} = \left(\mathsf{H}^{(m,d)}\right)^{-1} \vec{\mathsf{M}}^{(m)} \, .
\end{equation}
With the coefficients we can solve for $\delta_{m+1,k}$ by finding the roots of the polynomial $\mathsf{R}_{m,d}$.

\begin{figure}[!t]
\begin{center}
    \includegraphics[width=0.92\textwidth]{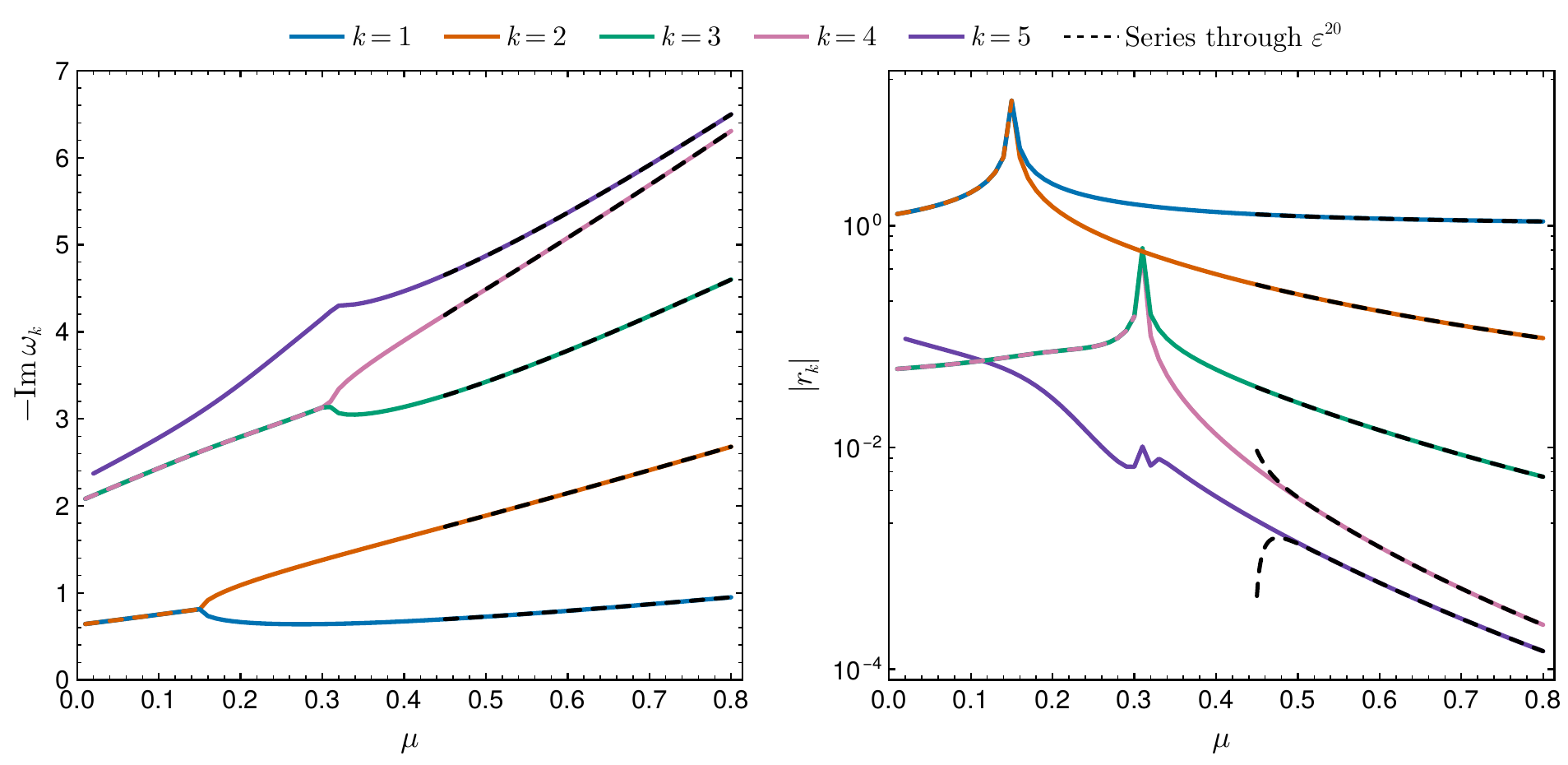}
    \caption{Comparison of the QNMs and residues between the large-$\mu$ expansion up to order $\varepsilon^{20}$ and those obtained from the Pad\'{e} approximant of the short-time Taylor series of the Green's function.
    }
    \label{fig:large_mu_series_comparison}
\end{center}
\end{figure}

Let us consider the level 4 resonances, where there are 2 branches. Using this method we find
\begin{align}
    \frac{\ii}{\mu} \omega_{4,1}(\varepsilon)
    = \, &
    7 
    +\frac{5 \varepsilon }{2}
    -\frac{11 \varepsilon ^2}{16}
    +\frac{31 \varepsilon^3}{128}
    -\frac{235 \varepsilon ^4}{2048}
    +\frac{27343\varepsilon ^5}{491520}
    -\frac{3544421 \varepsilon ^6}{117964800}
    +\frac{474470467 \varepsilon^7}{28311552000} 
    \nonumber \\
    &
    -\frac{3255299694191 \varepsilon^8}{332943851520000}
    +\frac{203888520464533 \varepsilon^9}{34959104409600000}
    -\frac{958442459503498681 \varepsilon^{10}}{268485921865728000000}
    + O(\varepsilon^{11})
    \, , \\
    \frac{\ii}{\mu} \omega_{4,2}(\varepsilon)
    = \, &
    7 
    +3 \varepsilon 
    -\frac{3 \varepsilon ^2}{8}
    +\frac{11 \varepsilon^3}{64}
    -\frac{529 \varepsilon ^4}{6144}
    +\frac{39487\varepsilon ^5}{737280}
    -\frac{6207593 \varepsilon ^6}{176947200}
    +\frac{1033141399 \varepsilon^7}{42467328000} 
    \nonumber \\
    & 
    -\frac{535223240969 \varepsilon^8}{31213486080000}
    +\frac{10237880903968819 \varepsilon^9}{839018505830400000}
    -\frac{1745037953255016179 \varepsilon^{10}}{201364441399296000000}
    + O(\varepsilon^{11})
    \, .
\end{align}
The residues are found to be
\begin{align}
    r_{4,1}(\varepsilon) = \, &
    -\frac{\varepsilon ^3}{192}
    +\frac{\varepsilon^4}{288}
    -\frac{29 \varepsilon ^5}{9216}
    +\frac{895 \varepsilon^6}{331776}
    -\frac{650513 \varepsilon ^7}{254803968}
    +\frac{40454111 \varepsilon^8}{16986931200}
    -\frac{160959759827\varepsilon ^9}{73383542784000}
    \nonumber \\
    & 
    + \frac{60413881772033 \varepsilon ^{10}}{30821087969280000}
    + O(\varepsilon^{11}) \, , 
    \\
    r_{4,2}(\varepsilon) = \, &
    -\frac{\varepsilon ^3}{256}
    +\frac{\varepsilon^4}{192}
    -\frac{59 \varepsilon ^5}{12288}
    +\frac{3025\varepsilon ^6}{884736}
    -\frac{613481 \varepsilon ^7}{339738624}
    +\frac{4282063 \varepsilon^8}{11324620800}
    +\frac{32922485543\varepsilon ^9}{48922361856000} 
    \nonumber \\
    &
    -\frac{6771824433457 \varepsilon ^{10}}{5136847994880000}
    + O(\varepsilon^{11}) \, .
\end{align}
In \cref{fig:large_mu_series_comparison}, we compare these large-$\mu$ series up to order $\varepsilon^{20}$ with the Pad\'e continuation of the short-time Taylor expansion of the retarded Green's function.

Note that with the Hankel matrix \eqref{eq:large_mu_moment_Hankel} we can also find the number of branches (degeneracy) at each level. Explicitly, the degeneracy at level $m+1$ is given by the matrix rank of the sufficiently large Hankel matrix
\begin{equation}
    d_{m+1} = \lim_{k \rightarrow \infty} \rank [\mathsf{H}^{(m, k)}] \, .
\end{equation}
The results for the low-lying levels are shown in \cref{tab:Hankel_ranks}, which are consistent with the degeneracy pattern we find from Pad\'{e} approximants of the short-time Taylor expansion.
\begin{table}[!t]
\begin{center}
    \begin{tabular}{c c c c c c c c}
        \hline
        level & 1 & 2 & 3 & 4 & 5 & 6 & 7\\
        Hankel rank & 1 & 1 & 1 & 2 & 4 & 8 & 17 \\
        \hline
    \end{tabular}
        \caption{Hankel matrix ranks resolved through order $\varepsilon^{60}$ for the first seven levels.}
    \label{tab:Hankel_ranks}
\end{center}
\end{table}

\section{Relation between QNMs and the OTOC in frequency domain}
\label{app:qnmlypfreq}

In this appendix, we solve for the relative-time OTOC $f(t)$ in the exponential-growth regime $1\ll T \lesssim\tau_{\mathrm{Ehr}}$, where $T=(t_1+t_2)/2$, $t=t_1-t_2$, and $\tau_{\mathrm{Ehr}}$ is the Ehrenfest time of scrambling time. We determine the OTOC and Lyapunov exponent~$\lambda_{\mathrm{L}}$ from the obtained QNMs, the poles of the retarded Green's function. Starting from an $M$-mode resonance approximation of $G^{\mathrm{R}}(\omega)$, we identify $M$ seed modes of $f(t)$ and show how multiplication by the rung function $R(t)$ in \cref{eq:OTOC_kerel} generates higher-order modes. The coefficients corresponding to the QNMs are subsequently found by matching the poles on both sides of the ladder equation. We derive the shell recursion and matching conditions of \cref{subsec:recursion_relation_and_matching_conditions} by equating residues in frequency space.

\subsection{Recursion relations and matching conditions}

Recall the ladder equation in frequency space reads
\begin{align}
    \label{eq:ladder_frequency}
    f(\omega) & = A(\omega; \lambda) g(\omega)
    = G^{\mathrm{R}}\biggl(\omega + \ii \frac{\lambda}{2}\biggr) G^{\mathrm{R}}\biggl(-\omega + \ii \frac{\lambda}{2}\biggr) g(\omega) \, ,  \\
	g(t) & = R(t) f(t) , \qquad  
	R(t) = \ii^{q} (q-1) J^2 [G^>(t)]^{q-2} \, .
\end{align}
The Green's function satisfies an approximation
\begin{align}
	G^{\mathrm{R}}(\omega) \approx \sum_{k=1}^M \frac{r_k}{\omega - \omega_k} \, , 
\end{align}
where $M$ denotes the number of retained quasi-normal modes. For the parameters shown in Fig.~\ref{fig:dodvdm}, the approximately exponential decrease of the residues, $|r_k|\sim e^{-\alpha|\omega_k|}$ with $\alpha>0$, provides empirical support for this truncation.

To derive the higher-order modes that enter in the kernel equation, we introduce $\vec{\omega}=\sum_{k=1}^M \omega_{k}\vec{e}_k$, where $\vec e_k$ are the unit basis vectors in $\mathbb N^M$. 
A general resonance is labeled by $\vec n\in\mathbb N^M$, with $\Omega_{\vec n}\equiv -\ii a_{\vec{n}} =\vec n\cdot\vec\omega-\ii\lambda/2$ and $\vec n\cdot\vec\omega=\sum_{k=1}^M n_k\omega_k$. 

At infinite temperature, $\beta=0$, we have $G^{\mathrm{R}}(t)=2\theta(t)G^>(t)$. This leads to the resonance expansion of the rung function $R$ as
\begin{align}
    R(t) & = \sum_{\abs{\vec{m}} = q-2} R_{\vec{m}} \e^{-\ii \vec{m} \cdot \vec{\omega} \abs{t}} \, , \\
    R_{\vec{m}} & = R_0 (q-2)! \prod_{k=1}^{M} \frac{r_{k}^{m_k}}{m_k!} \, ,
    \quad
    R_{0} \equiv - \frac{(q-1)J^2}{2^{q-2}} \, .
\label{eq:Rt_resonance}
\end{align}
Acting the term $R_{\vec{m}} \e^{-\ii \vec{m} \cdot \vec{\omega} \abs{t}}$ in $R$ on a mode $\e^{-\ii\Omega_{\vec{n}}|t|}$ in $f$ induces a map $\Omega_{\vec{n}} \mapsto \Omega_{\vec{n}+\vec{m}}$, leading to the change of norm $|\vec{n}+\vec{m}| - |\vec{n}| = q-2$. It means that the resonances in $f$ can be classified into a series of shells:
\begin{align} \label{eq:f_resonance}
    & f(t) = \sum_{d=0}^{\infty} \sum_{\vec{n} \in \mathcal{S}_d} f_{\vec{n}} \e^{- \ii \Omega_{\vec{n}} |t|} \, ,
    \qquad
    \Omega_{\vec{n}} \equiv -\ii\frac{\lambda}{2} +  \vec{n} \cdot \vec{\omega} \, ,
\end{align}
so that in frequency space, 
\begin{equation}
    \label{eq:appendix_E_f_omega}
    f(\omega) = \sum_{d=0}^{\infty} \sum_{\vec{n} \in \mathcal{S}_d}  \frac{2 \ii \Omega_{\vec{n}}}{\omega^2 -\Omega_{\vec{n}}^2} f_{\vec{n}} \, ,
\end{equation}
where $\mathcal{S}_d$ represents a ``shell'' at the ``depth'' $d$, defined as  
\begin{equation} 
    \label{eq:shell}
    \mathcal{S}_d \equiv \bigl\{ \vec{n} \bigm| \vec{n} \in \mathbb{N}^{M} \, , |\vec{n}| = 1 + d(q-2) \bigr\} \, .
\end{equation}
Explicitly, every $\vec n\in\mathcal S_d$ can be reached from a seed $\vec{e}_k$ with $d$ successive rung insertions, so that is can be written as $\vec n=\vec e_k+\sum_{i=1}^d\vec m_i$, with $|\vec m_i|=q-2$, for some seed index $k$. This decomposition is generally nonunique, corresponding to different paths that connect the seed $\vec{e}_k$ to $\vec{n}$. This results in the norm $|\vec{n}|=1 + d(q-2)$ given above. The numerator in \cref{eq:appendix_E_f_omega} arises due to the Fourier transform
of the absolute value $|t|$. 

Next, we determine the coefficients $f_{\vec{n}}$ by matching the poles and residues on both sides of $f(\omega)=A(\omega;\lambda)g(\omega)$. The $M$ (lowest-order) seed poles with $|\vec{n}|=1$ originate from $A(\omega;\lambda)$, whereas the higher-order poles with $|\vec{n}|>1$ arise from $g(\omega)$. Matching residues at the seed poles provides $M$ equations that determine the seed coefficients $f_{\vec{e}_k}$, while matching at the higher-order poles yields a recursion for $f_{\vec{n}}$ between successive shells, which reads 
\begin{align} 
    \label{eq:fn_recursion}
	&\lim_{\omega \to \Omega_{\vec{n}}} (\omega -\Omega_{\vec{n}})f(\omega) = A(\Omega_{\vec{n}};\lambda) \lim_{\omega \to \Omega_{\vec{n}}} (\omega -\Omega_{\vec{n}})g(\omega) \, , \quad 
    \abs{\vec{n}} > 1 \, , \notag\\
\Longrightarrow \qquad & f_{\vec{n}} = A(\Omega_{\vec{n}};\lambda)  \sum_{\substack{ \vec{m}\in \mathcal{S}_{d-1} \\ |\vec{n} -\vec{m}|=q-2} }   R_{\vec{n} - \vec{m}} f_{\vec{m}} \, ,\qquad \vec{n} \in \mathcal{S}_{d},
    \quad
    \abs{\vec{n}} > 1 \, .
\end{align} 
To evaluate these residues explicitly, we use the resonance expansion of $g(t)=R(t)f(t)$:
\begin{align} 
    & g(t) = \sum_{d=1}^{\infty} \sum_{\vec{n} \in \mathcal{S}_d} g_{\vec{n}} \e^{-\ii\Omega_{\vec{n}}|t|} \, , \qquad
	g_{\vec{n}} = \sum_{\substack{ \vec{m}\in \mathcal{S}_{d-1} \\ |\vec{n} -\vec{m}|=q-2}  } R_{\vec{n} - \vec{m}} f_{\vec{m}} \, , \\
\Longrightarrow \qquad & g(\omega) = \sum_{d=1}^{\infty} \sum_{\vec{n} \in \mathcal{S}_d} \frac{2\ii\Omega_{\vec{n}}  }{\omega^2 - \Omega_{\vec{n}}^2 } g_{\vec{n}}  \, ,  \\
\Longrightarrow \qquad & \mathrm{Res}_{\omega = \Omega_{\vec{n}}} [ g(\omega) ] = \ii g_{\vec{n}},\qquad \vec{n}\in \mathcal{S}_d,~~d\geq 1 \, .
\end{align}

Iterating this recursion generates a sequence of descendant coefficients $f_{\vec{n}}$ in successive shells  $\mathcal{S}_d$, starting from the seed coefficients $f_{\vec{e}_k}$. We therefore introduce transfer matrices $T_{\vec{n},\vec{m}}$ that relate coefficients in any two shells. In particular, this allows us to express the higher-order coefficients in terms of the seed coefficients through $f_{\vec n}=\sum_{k=1}^M T_{\vec{n},\vec{e}_k}f_{\vec{e}_k}$, with $T_{\vec{e}_i,\vec{e}_j}=\delta_{ij}$. This form is adapted to the construction of $\mathcal E_{kl}$ below.

At a seed pole $\Omega_{\vec{e}_k}$, the function $g(\omega)$ is regular. Matching the residues of $f(\omega)$ and $A(\omega;\lambda)g(\omega)$ therefore gives 
\begin{equation} 
    f_{\vec{e}_k} = c(\Omega_{\vec{e}_k}) \sum_{d=1}^{\infty}\sum_{\vec{s}\in \mathcal{S}_d} \frac{2\Omega_{\vec{s}}}{\Omega_{\vec{e}_k}^2 - \Omega_{\vec{s}}^2} ~g_{\vec{s}} \, ,
\label{eq:fn_seed}
\end{equation}  
where $c(\Omega_{\vec{e}_k})$ denotes the residue of $A(\omega;\lambda)$ at the pole $\Omega_{\vec{e}_k}$ 
\begin{equation} 
     c(\Omega_{\vec{e}_k})= \lim_{\omega \to \Omega_{\vec{e}_k}} (\omega - \Omega_{\vec{e}_k}) A(\omega;\lambda) = r_k G^{\mathrm{R}}(-\omega_{k} +\ii\lambda) \, . 
\end{equation}  
Using the transfer matrices, $g_{\vec{s}}$ can be expressed as
\begin{equation} 
     g_{\vec{s}} = \sum_{\substack{ \vec{m}\in \mathcal{S}_{d-1} \\ |\vec{s} -\vec{m}|=q-2} \\ } \sum_{k=1}^M R_{\vec{s} -\vec{m}} T_{\vec{m},\vec{e}_k} f_{\vec{e}_k} \, .
\label{eq:gs_transform_matrix}
\end{equation}
Substituting these expressions into the seed-pole relations \eqref{eq:fn_seed} yields the homogeneous linear system  
\begin{equation} 
     \sum_{\ell=1}^M \mathcal{E}_{k\ell}(\lambda) f_{\vec{e}_\ell} = 0 \, ,
\end{equation}
where 
\begin{equation} 
     \mathcal{E}_{k\ell}(\lambda) = \delta_{k\ell} - c(\Omega_{\vec{e}_k}) \sum_{d=1}^{\infty}\sum_{\vec{s}\in \mathcal{S}_d}  \frac{2\Omega_{\vec{s}}}{\Omega_{\vec{e}_k}^2 - \Omega_{\vec{s}}^2} \sum_{\substack{ \vec{m}\in \mathcal{S}_{d-1} \\ |\vec{s} -\vec{m}|=q-2} \\ } R_{\vec{s} -\vec{m}} T_{\vec{m},\vec{e}_\ell} \, . 
\end{equation}  
A nontrivial set of seed coefficients exists only when
\begin{equation} 
     \det\mathcal{E}(\lambda_{\mathrm{L}}) = 0 \, .
\end{equation}
As in \cref{subsec:recursion_relation_and_matching_conditions}, the largest real root of this equation gives the Lyapunov exponent $\lambda_{\mathrm{L}}$. In a numerical implementation, the sum over shells is truncated at a finite depth $d_{\max}$, and convergence is checked by increasing $d_{\max}$.

\subsection{One-mode approximation}

For $M=1$, there is a single seed mode, $\Omega_{\vec{e}_1} = \omega_1 - \ii\frac{\lambda}{2}$. Repeated multiplication by the rung function $R$ generates the higher-order modes $\Omega_{n_d\vec{e}_1}$, where $n_d = 1 + d(q-2)$ and $d=0,1,\dots$ The seed mode corresponds to $d=0$, whereas the higher-order modes have $d\geq1$. The one-mode retarded Green's function is equal to
\begin{align} 
	G^{\mathrm{R}}(\omega) = \frac{r_1}{\omega - \omega_1} \, . 
\end{align}
The gives the rail factor $A(\omega;\lambda)$ 
\begin{align} 
	A(\omega;\lambda) = G^{\mathrm{R}}\biggl(\omega + \ii\frac{\lambda}{2}\biggr) G^{\mathrm{R}}\biggl(-\omega + \ii\frac{\lambda}{2}\biggr) = -\frac{r_1^2}{\omega^2 -\Omega_{\vec{e}_1}^2} \, ,
\end{align}
and the rung function $R(t)$ is equal to
\begin{align} 
	R(t) = \ii^q (q-1)J^2 [G^>(t)]^{q-2} = R_0 r_1^{q-2} \e^{-\ii (q-2)\omega_1 |t|}, \qquad R_0 = -\frac{(q-1)J^2}{2^{q-2}} \, .
\end{align}
Consequently, for $t>0$, transforming \cref{eq:ladder_frequency} back to the time domain gives   
\begin{align} 
	& -(\omega^2 - \Omega_{\vec{e}_1}^2 )f(\omega) - r_1^2 [R * f](\omega) =0 \, ,  \notag\\
\Longrightarrow \qquad & (\partial_t^2 - a_1^2)f + V_1 e^{- (q-2)\Gamma_1 |t|} f(t) = 0 \, , 
\end{align}
where
\begin{align} 
	a_1 = \Gamma_1 + \frac{\lambda}{2} \, , 
    \qquad V_1 = - R_0 r_1^q \, .
\end{align}
As in \cref{subsec:one_mode_calculation}, we consider the regime beyond the first exceptional point $\mu>\mu_c\simeq 0.151$, where the leading pole is purely imaginary, $\omega_1=-\ii\Gamma_1$ with $\Gamma_1>0$, and its residue is real and positive. For $\lambda_{\mathrm{L}}\geq 0$, the parameters $a_1$ and $V_1$ are then positive.

The solution selected by the decaying asymptotic behavior as $t\to \infty$, or equivalently $u\to 0$, is 
\begin{align} 
	f(u) = \mathcal{N} J_{\nu}(u), \qquad u = u_0 e^{- (q-2)\Gamma_1 |t|/2},~~ u_0 = \frac{2\sqrt{V_1}}{ (q-2)\Gamma_1},~~ \nu=\frac{2 a_1 }{ (q-2)\Gamma_1} \, ,
\end{align}
where $\mathcal N$ is an overall normalization.

The boundary condition at $t=0$ follows from the seed-pole equation~\eqref{eq:fn_seed}, combined with the recursion relation~\eqref{eq:fn_recursion}. Explicitly, \cref{eq:fn_recursion} relates the coefficients in adjacent shells as follows:
\begin{align} 
	f_{n_d\vec{e}_1} = A(\Omega_{n_d\vec{e}_1};\lambda) R_{(q-2)\vec{e}_1} f_{n_{d-1}\vec{e}_1}  
		= \frac{V_1}{\Omega_{n_d\vec{e}_1}^2 - \Omega_{\vec{e}_1}^2 } f_{n_{d-1}\vec{e}_1} \, .
\end{align}
Substituting this recursion into \cref{eq:fn_seed} and using $c(\Omega_{\vec e_1})=-r_1^2/(2\Omega_{\vec e_1})$ and $R_{(q-2)\vec e_1}=R_0r_1^{q-2}$, we obtain 
\begin{align} 
	f_{\vec{e}_1} =& c(\Omega_{\vec{e}_1}) \sum_{d=1}^{\infty} \frac{2\Omega_{n_d \vec{e}_1}}{\Omega_{\vec{e}_1}^2 - \Omega_{n_d\vec{e}_1}^2 } g_{n_d\vec{e}_1}  \notag\\
	=& c(\Omega_{\vec{e}_1})  \sum_{d=1}^{\infty} \frac{2\Omega_{n_d \vec{e}_1}}{\Omega_{\vec{e}_1}^2 - \Omega_{n_d\vec{e}_1}^2 } R_{(q-2)\vec{e}_1} f_{n_{d-1}\vec{e}_1}   \notag\\
	=& -\frac{r_1^2}{2\Omega_{\vec{e}_1}} \sum_{d=1}^{\infty} \frac{2\Omega_{n_d \vec{e}_1}}{\Omega_{\vec{e}_1}^2 - \Omega_{n_d\vec{e}_1}^2 } R_0 r_1^{q-2} f_{n_{d-1}\vec{e}_1}   \notag\\
	=& -\frac{1}{2\Omega_{\vec{e}_1}} \sum_{d=1}^{\infty} 2\Omega_{n_d \vec{e}_1} f_{n_{d}\vec{e}_1} \, , \notag\\
\Longrightarrow \qquad & \sum_{d=0}^{\infty} \Omega_{n_d \vec{e}_1} f_{n_{d}\vec{e}_1} = 0 \, .
\end{align}
For $M=1$, the mode expansion reads $f(t)=\sum_{d=0}^{\infty}f_{n_d\vec \e_1}\e^{-\ii\Omega_{n_d\vec e_1}|t|}$. Consequently, $f'(0^+)=-\ii\sum_{d=0}^{\infty}\Omega_{n_d\vec e_1}f_{n_d\vec e_1}$, so the constraint obtained above is equivalent to 
\begin{align} 
f'(0^+) = 0 \, ,
\end{align}
Since $u'(0^+)=-(q-2)\Gamma_1 u_0/2\neq0$, this condition reduces to  
\begin{align} 
J'_\nu(u_0)=0 \qquad \Rightarrow \qquad \lambda_L = [(q-2)\nu -2]\Gamma_1 \, ,
\end{align}
after applying $a_1 = \Gamma_1 + \lambda/2$ and $\nu=2a_1/ [(q-2)\Gamma_1]$.

\bibliographystyle{jhep}
\bibliography{refs.bib}
\end{document}